\documentclass[sigconf,10pt,nonacm]{acmart}
\hypersetup{keeppdfinfo}
\setcopyright{none}

\usepackage{siunitx}
\usepackage{enumitem}
\usepackage{subcaption}
\usepackage{xspace}
\usepackage{graphicx}

\newcommand{\sys}{$\mu$\textsc{Mic}\xspace}

\makeatletter
\renewcommand{\@mkauthors@iii}{%
  \global\setbox\mktitle@bx=\vbox{%
    \unvbox\mktitle@bx\medskip
    \centering
    \def\@author##1{\def\@currentauthors{##1}}%
    \def\email##1##2{%
      \begin{minipage}[t]{.320\textwidth}\centering
        {\large\@currentauthors\par}%
        {\small\sffamily\urlstyle{same}\href{mailto:##2}{\nolinkurl{##2}}\par}%
      \end{minipage}}%
    \def\and{\hskip .010\textwidth}%
    \def\affiliation##1##2{\par\smallskip{\large ##2\par}}%
    \def\institution##1{##1}%
    \lineskip=5pt\lineskiplimit=4pt
    \noindent\addresses\par\medskip}}
\makeatother

\begin{document}
\captionsetup[figure]{font=small,skip=4pt,justification=raggedright}
\captionsetup[subfigure]{font=small,skip=2pt,justification=centering}

\date{}

\title{\texorpdfstring{$\mu$Mic}{\textmu Mic}: Scalable Distributed Audio Streaming with Concurrent Backscatter}

\author{Fengyuan Zhu}
\email{jsqdzhufengyuan@sjtu.edu.cn}
\author{Ruoxi Liu}
\email{liuruoxi@sjtu.edu.cn}
\author{Geduo Huang}
\email{godot_h@sjtu.edu.cn}
\author{Tianze Cao}
\email{ctzzsjtu@sjtu.edu.cn}
\author{Haojin Zhu}
\email{zhu-hj@cs.sjtu.edu.cn}
\author{Xiaohua Tian}
\authornote{Xiaohua Tian is the corresponding author.}
\email{xtian@sjtu.edu.cn}
\affiliation{\institution{Shanghai Jiao Tong University}}

\begin{abstract}
Centralized microphone arrays capture an entire room from one installation, but their performance remains coupled to source--array distance, room acoustics, and the reliability of downstream localization and active-speaker inference.
Active wireless microphones move the sensor close to each participant, at the cost of distributing batteries, charging, and radio hardware with the microphones.
We present \sys, a scalable distributed analog-backscatter microphone system
that moves RF carrier generation and multi-channel recovery to powered
infrastructure. First, \sys combines analog frequency modulation (FM) with
frequency-division multiple access (FDMA): each tag is assigned a subband and
maps microphone voltage onto an \emph{uncertain subcarrier} whose center
frequency drifts within that subband, allowing independent tags to stream
concurrently without tag-to-tag coordination. Second, \sys eliminates
one-by-one per-tag digital downconversion with an FFT receiver inspired by
orthogonal frequency-division multiplexing (OFDM). One shared FFT per frame
performs parallel digital downconversion across all tag subbands; the
infrastructure receiver then locates each uncertain subcarrier and digitally
recovers its FM waveform. The complete printed circuit board (PCB) tag,
including its audio front end, consumes a measured 544\,$\mu$W; for the same
battery capacity, this projects $122\times$ the operating time of DJI Mic~3.
It supports ten concurrent tags and delivers \emph{clearly intelligible English
speech}---Short-Time Objective Intelligibility (STOI): 0.801---at an indoor
line-of-sight (LoS) midpoint distance of 20\,m ($d_1=d_2=20$\,m).
\end{abstract}

\maketitle
\pagestyle{plain}
\setlength{\abovedisplayskip}{4pt plus 2pt minus 2pt}
\setlength{\belowdisplayskip}{4pt plus 2pt minus 2pt}
\setlength{\abovedisplayshortskip}{3pt plus 1pt}
\setlength{\belowdisplayshortskip}{4pt plus 1pt}

\vspace{-2mm}
\section{Introduction}
\vspace{-1mm}

Online meetings with multiple participants in one room often rely on a
centralized microphone array.  A single installed device is convenient and can
support beamforming and active-speaker detection.  But its performance is
placement-sensitive.  Speech from a distant participant follows a longer,
reverberant acoustic path, while localization and active-speaker inference
remain vulnerable to noise, interference, and speech
inactivity~\cite{evers2020locata}.  Distant speakers may therefore be captured
poorly or missed entirely.

Adding microphone elements can increase array gain and spatial selectivity,
but typically increases analog-front-end, analog-to-digital converter (ADC) channel, and processing
complexity.  Even with these additions, a centralized array remains sensitive
to placement and requires dedicated hardware and installation in every
instrumented room.

An alternative is to distribute active wireless
microphones and place one near each speaker.  This shortens the acoustic path,
but it also distributes batteries, chargers, and active radios.

For a concrete current reference, DJI Mic~3 supports up to four microphone devices and four separate tracks on supported cameras or software; its U.S. four-device bundle is listed at \$427~\cite{djiMic3Store2026}.
Each microphone device contains a 0.531\,Wh lithium-ion battery, operates for 8 hours under DJI's stated test conditions, and takes approximately 50 minutes to charge~\cite{djiMic3Specs2026}.
DJI Mic~3 therefore illustrates the scaling cost of active distributed capture:
concurrent recording is capped at four microphone devices, a four-device setup
costs \$427, and every device adds a recurring charging task.

\begin{figure}[t]
\centering
\includegraphics[width=0.97\columnwidth]{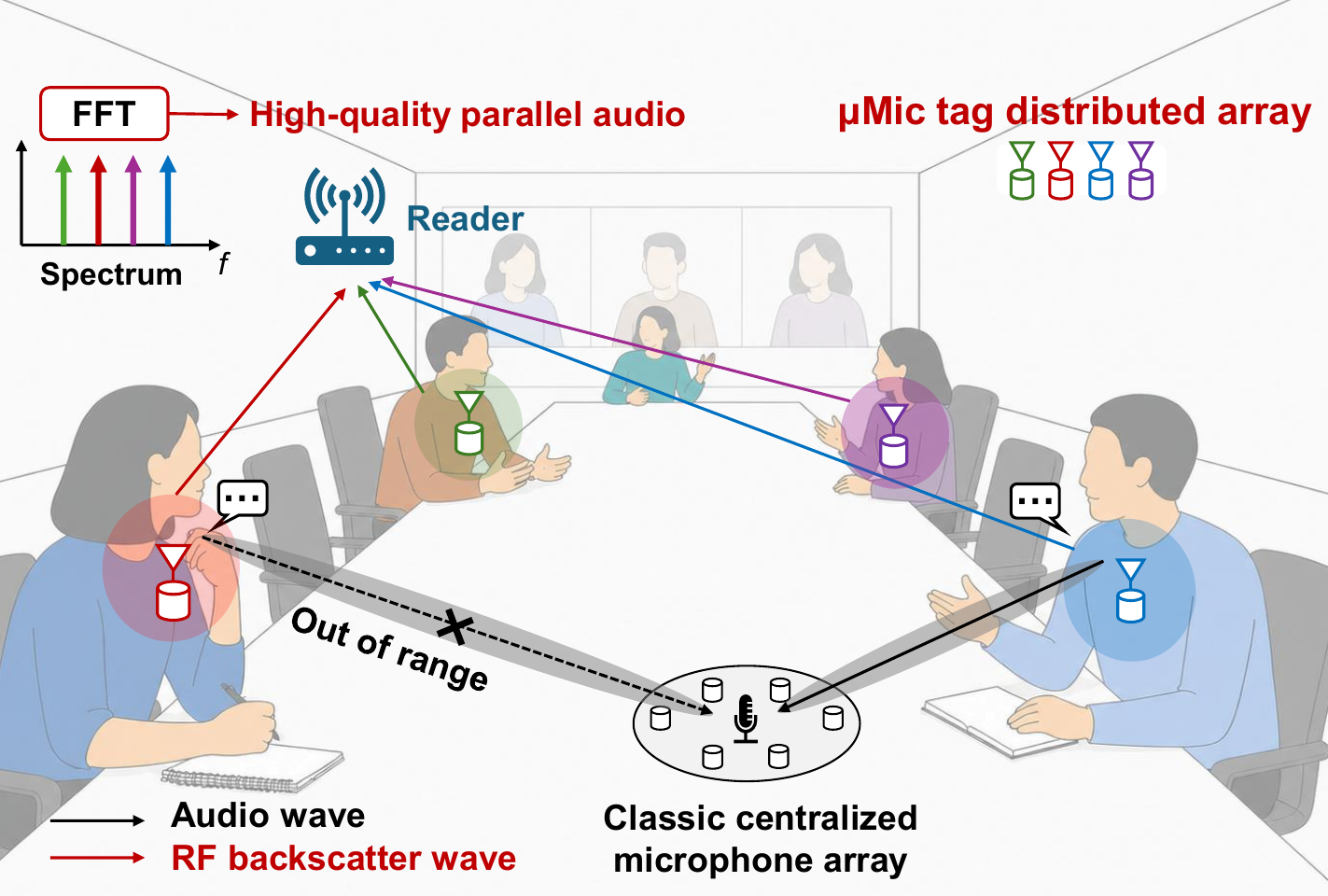}
\caption{\sys enables concurrent, high-fidelity audio through distributed
backscatter, while a centralized microphone array loses quality for distant
speakers.}
\Description{A conference-room comparison between a conventional centralized
microphone array and distributed per-participant muMic tags. Colored links
connect four tags to the Tx/Rx infrastructure, and the Rx FFT separates
parallel audio subcarriers.}
\label{fig:teaser}
\end{figure}

In this paper, we ask: \emph{Can we enable scalable, high-fidelity
distributed wireless microphones with near-zero-power tags and minimal
maintenance?}  Here, near-zero power denotes sub-milliwatt tag operation rather
than battery-free operation; the prototype and IC projections are quantified
below.  Backscatter communication is a leading route to near-zero-power wireless connectivity
~\cite{liu2013ambient,kellogg2014wifi,Mazaheri2021mmTagmillimeterwave,Guo2022RFTransformerUnified,Qian2023UniScatterMetamaterialBackscatter,Okubo2024IntegratedTwoway,bhat2024zensetag,Dong2025PassiveBLETowardsFully,Li2026SingleChainAnalog,Zhao2026DeformInformPersistent,Dsouza2026CheetahNewParadigm}:
a tag modulates an externally supplied carrier rather than generating RF
itself, moving carrier generation and signal recovery to powered
infrastructure.  Analog backscatter has already been applied to microphones,
including battery-free telephony~\cite{talla2017batteryfree}, FM
audio~\cite{wang2017fm}, synchronized tracks from a co-located
array~\cite{zhao2021microphone}, in-band Wi-Fi audio~\cite{zou2025satori}, and
batteryless FM voice~\cite{wang2025tagmic}.
However, existing systems do not jointly support independent near-speaker
tags, scalable concurrent access, high-fidelity speech recovery, and
room-scale operation.

We present \sys, a distributed analog-backscatter microphone system that
places an independent tag near each participant while moving carrier
generation and multi-channel recovery to infrastructure.  An infrastructure
transmitter (Tx) emits a continuous RF tone.  Within its assigned subband, each tag maps
microphone voltage to the instantaneous frequency of an \emph{uncertain
subcarrier}, whose center frequency is not known a priori because of the
low-power oscillator's short-term frequency drift.  The infrastructure receiver (Rx) follows an
OFDM-like FFT flow to locate the actual subcarrier within each assigned
subband, separate the concurrent
channels in frequency, and digitally recover one audio waveform per tag.

Three challenges shape the design.

\textbf{C1: Preserve fidelity without sacrificing reflection efficiency.}
Amplitude modulation (AM) maps audio to the separation between a reference and a variable reflection
state, so the unknown path gain scales the recovered amplitude and samples near
the reference produce a weak frequency-shifted component.  Phase modulation (PM) maps audio to
reflected phase, but the received phase also contains the cascaded channel
phase~\cite{na2023leggiero,zou2025satori}.  For two reflection states, the
modulation power scales with
$\alpha=|\Gamma_1-\Gamma_2|^2/4$~\cite{kellogg2016passivewifi}.  Reaching
$\alpha=1$ requires antipodal unit-magnitude states; continuously varying an
AM or PM data state makes $\alpha<1$ over part of the audio range.

\textbf{C2: Separate concurrent uncertain subcarriers.}
FDMA requires every tag to create a different frequency shift into its assigned
subband.  \sys generates this shift with a low-power oscillator, whose
short-term frequency drift makes the actual center frequency uncertain.  The
center must isolate the FM fundamental from its own switching harmonics, while
the assigned subband must contain the uncertain center and audio excursion
without overlapping adjacent tags. Fig.~\ref{fig:vco_drift} characterizes this drift for three representative LTC6990 configurations.

\textbf{C3: Efficiently demodulate many FDMA audio channels.}
A conventional analog FDMA receiver first isolates every channel with a
dedicated high-order filter and then demodulates it with a separate signal
chain.  Replicating this filter-and-demodulator chain for every tag scales
poorly; the Rx instead needs a shared architecture that separates all
uncertain subcarriers and recovers their audio in parallel.

\sys addresses these challenges through three corresponding choices.

\textbf{D1: FM rather than AM or PM for channel-robust fidelity.}
AM varies the separation between the two reflection states, while PM rotates
that separation with the audio sample; both expose the recovered waveform to
the cascaded channel and can weaken the frequency-shifted component.  \sys
instead toggles two fixed, antipodal states and places audio in their switching
rate.  The FM modulation index then provides a direct fidelity--bandwidth knob:
larger frequency deviation improves recovery above the FM threshold but
occupies more spectrum.

\textbf{D2: Subcarrier choice for FDMA.}
Each tag receives a subband rather than an exact frequency.  Its nominal center
must first place the desired FM fundamental beyond the tag's own switching
harmonics; the subband and inter-tag spacing must then accommodate FM
excursion, center-frequency drift, measured spectral occupancy, and
Rx-filter transitions.  Independent tags can consequently operate without
run-time coordination.

\textbf{D3: An OFDM-like shared-FFT receiver.}
A single wideband FFT per frame simultaneously exposes all assigned tag
subbands and removes the need for full-rate digital downconversion separately
for every tag.  Within each subband, the Rx locates the uncertain subcarrier,
applies complex multi-bin correction, compensates residual off-grid frequency
at a low sample rate, and recovers the FM phase trajectory.  Thus, the
wideband transform is shared, while only lightweight subband-local processing
grows with the number of recovered audio streams.

In summary, this paper makes three contributions:
\begin{itemize}[leftmargin=*,nosep]
\item We formulate the distributed audio-backscatter operating point and distinguish the three capture architectures by acoustic geometry and tag-side responsibilities.
\item We design an FM/FDMA architecture that assigns subbands to uncertain tag
subcarriers, together with a shared-FFT receiver that performs complex
multi-bin correction and parallel low-rate FM recovery without separate
full-rate digital downconversion for every tag.
\item We evaluate \sys with sustained English news and Mandarin prose,
matched-ADC and automatic speech recognition (ASR) comparisons, human-blocked and room-scale midpoint links,
and ten-tag concurrent operation.
\end{itemize}

We build a 4.5\,cm $\times$ 3\,cm two-layer commercial off-the-shelf (COTS) PCB prototype for FM generation and RF-switch drive. It consumes $544\,\mu\mathrm{W}$ continuously: $292\,\mu\mathrm{W}$ for the microphone and audio amplifier and $252\,\mu\mathrm{W}$ for modulation. At volume, each tag is estimated at \$4.4--\$6.6 versus roughly \$107 per device in the \$427 four-device DJI bundle, suggesting a potential 16--24$\times$ unit-cost advantage~\cite{djiMic3Store2026}. A 0.531\,Wh DJI Mic~3 battery would ideally power the prototype for 40.7~days, or \textbf{122$\times$} its stated 8-hour runtime~\cite{djiMic3Specs2026}. We also design an IC implementation whose simulated VCO-and-driver core consumes 1.012--2.874\,$\mu$W; with the $292\,\mu\mathrm{W}$ audio front end, the complete tag consumes 293.0--294.9\,$\mu$W. The same battery would ideally support 75.0--75.5~days, or \textbf{225--227$\times$} the DJI runtime. These estimates ignore conversion loss and battery self-discharge.

With the selected 40\,kHz programmed FM span, \sys reaches a Virtual Speech Quality Objective Listener (ViSQOL) score of 3.68 while requiring substantially less measured frequency excursion than the wider 60--80\,kHz settings. On English and Mandarin reading passages, \sys differs from an ADC baseline that directly samples the same raw waveform at the microphone front end by only 0.0012 STOI and 0.022 ViSQOL mean opinion score (MOS)~\cite{taal2011stoi,hines2015visqol}. Across the FM-sensitivity sweep, ViSQOL peaks at 3.76, exceeding Satori's approximately 3.6 upper end. Satori reaches MOS 3 at a signal-to-noise ratio (SNR) of 10\,dB---a $10\times$ linear power ratio---with $(d_1,d_2)=(0.5,30)$\,m~\cite{zou2025satori}. \sys further supports ten concurrent tags and retains STOI 0.801 for English and 0.734 for Mandarin at $(d_1,d_2)=(20,20)$\,m.

The rest of this paper is organized as follows.
Section~\ref{sec:background} compares capture architectures and develops the
design gaps for distributed audio backscatter.
Sections~\ref{sec:design}--\ref{sec:implementation} present the \sys design and implementation.
Section~\ref{sec:evaluation} evaluates FM sensitivity, audio fidelity and
downstream tasks, indoor range and blockage, and concurrent operation.
Section~\ref{sec:related} discusses related work, and Section~\ref{sec:conclusion} concludes.

\vspace{-2mm}
\section{Distributed Audio Capture: Motivation and Design Gaps}
\label{sec:background}
\vspace{-1mm}

We compare three meeting-capture architectures, explain why analog backscatter
is attractive for distributed microphones, and identify the remaining design
gaps.

\vspace{-2mm}
\subsection{Capture Architecture Comparison}
\vspace{-1mm}

\textbf{Centralized microphone arrays} place multiple acoustic elements at one
room location.  The array can exploit inter-element phase and amplitude
differences, but all microphones capture a participant through broadly similar
room-scale acoustic paths.  Beamforming and localization can improve spatial
selectivity; they do not move the microphones closer to a distant speaker, and
remain sensitive to reverberation, interference, and inactive
speech~\cite{evers2020locata}.

\textbf{Distributed active wireless microphones} place one microphone device
near each participant.  A generic active device digitizes its microphone signal
with a local ADC and clock, encodes and packetizes the resulting samples, and
transmits them through an active radio.  The receiver must recover these
independently clocked packet streams and align them to a common multi-track
timeline.  This architecture shortens the acoustic path, but replicates an ADC,
clock, audio encoding and buffering, active radio, battery, and charging
workflow at every participant.  DJI Mic~3 illustrates this scaling boundary:
it supports up to four microphone devices, its four-device bundle is listed at
\$427, and each device has an 8-hour stated runtime and an approximately
50-minute charging time~\cite{djiMic3Specs2026,djiMic3Store2026}.

\textbf{Distributed analog backscatter} seeks the same near-speaker placement
without replicating the digital chain.  Each tag leaves its microphone waveform
continuous and directly modulates its antenna load; no local ADC, codec,
packetization, or tag-to-tag clock is required.  All tag signals superpose over
the air and can be sampled by one wideband ADC at the Rx, so the recovered
tracks share one sampling clock.  Even a 40\,m differential RF path contributes
only 0.133\,$\mu$s of delay, far below the 20.8\,$\mu$s sample period of
48\,kHz audio.  Acoustic arrival-time differences between microphone locations
remain part of the captured scene.

\vspace{-2mm}
\subsection{Why Analog Audio Backscatter?}
\vspace{-1mm}

Digital audio backscatter first samples the microphone waveform and then
encodes the resulting bits.  For distributed capture, this places an ADC,
sampling clock, digital interface, buffering, and packet logic on every tag---
the same replicated chain that motivates moving away from active wireless
microphones.  Analog backscatter instead lets the microphone voltage control
the reflected waveform continuously, removing tag-side digitization and audio
encoding~\cite{talla2013hybrid,zhao2021microphone,zou2025satori}.

Prior systems instantiate analog audio in different ways.  \textbf{Microphone
Array Backscatter} polls and time-multiplexes up to eight co-located
microphones into one PPM or differential PPM (DPPM) waveform~\cite{zhao2021microphone}.  It provides
synchronous tracks for one physical array, but does not distribute independent
microphones among participants. \textbf{Satori} embeds audio in Wi-Fi symbols using varactor-based phase modulation
~\cite{na2023leggiero,zou2025satori}.  Its received phase remains coupled to the
Tx--tag--Rx channel phase, motivating reference and channel calibration.
\textbf{FM Backscatter} establishes that audio can control a backscatter
frequency trajectory~\cite{wang2017fm}, but does not design a complete
high-quality audio recovery pipeline or a parallel-decoding framework for
multiple independent tags.

\vspace{-2mm}
\subsection{Design Gaps}
\vspace{-1mm}

These systems leave three gaps for distributed meeting capture.

\textbf{G1: Room-scale, high-fidelity audio.}
All backscatter links incur double path loss; under ideal Friis scaling,
$P_{\mathrm{bs}}\propto1/(d_1^2d_2^2)$ for Tx--tag and tag--Rx distances
$d_1$ and $d_2$.  Phase embedding further couples the sensed value to received
channel phase and varies the separation between reflection states.  For modulation efficiency
$\alpha=|\Gamma_1-\Gamma_2|^2/4$, only antipodal unit-magnitude states reach
$\alpha=1$~\cite{kellogg2016passivewifi}; weaker reflection further compounds
the double path loss.  Satori reports acceptable MOS at 10\,dB SNR and
$(d_1,d_2)=(0.5,30)$\,m~\cite{zou2025satori}.  Under ideal product-distance
scaling, this corresponds to an equivalent midpoint distance of only
$\sqrt{d_1d_2}=\sqrt{15}=3.87$\,m.  Satori must also detect and align to ambient
Wi-Fi packets before embedding audio.  NanoScatter identifies such low-power
downlink wake-up and synchronization as a central range bottleneck in
concurrent backscatter~\cite{zhu2025nanoscatter}.  Distributed meeting capture
therefore needs high-fidelity modulation that preserves reflected power and
does not constrain tags to remain near the Tx.

\textbf{G2: Concurrent access across physically independent tags.}
The eight tracks in Microphone Array Backscatter are not eight wireless tags:
co-located microphones connect to one tag and share its polling clock,
baseband, and time-multiplexed waveform~\cite{zhao2021microphone}.  Their timing
and channel access are coordinated inside one hardware unit.  Distributed
capture is harder: every participant carries a separate tag with its own
oscillator, center-frequency drift, and distinct Tx--tag and tag--Rx
channels, and
there is no wired bus or common tag clock.  Concurrency must therefore separate
simultaneous audio from independently operating tags rather than multiplex
tracks that are already coordinated locally.

\textbf{G3: Efficient parallel demodulation.}
A conventional FDMA receiver isolates and demodulates each occupied channel
through a separate full-rate processing chain.  Repeating this wideband
processing for every microphone makes the receiver cost grow directly with
the number of active tags.  Distributed meeting capture instead needs a
shared wideband transform, with only subband-local correction and low-rate
audio recovery replicated per stream.

\vspace{-2mm}
\section{System Design}
\label{sec:design}

\subsection{Architecture and Signal Flow}

\subsubsection{System Overview}
\vspace{-1mm}

\begin{figure}[t]
\centering
\includegraphics[width=\columnwidth]{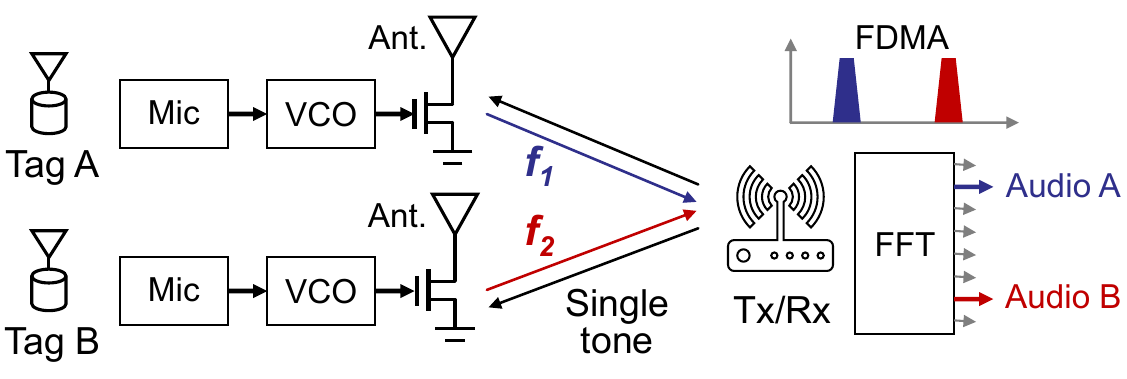}
\caption{System overview.}
\Description{Two distributed muMic tags contain microphone, VCO, RF switch,
and antenna signal chains.  The tags backscatter blue and red FM subcarriers
onto one shared Tx tone.  A shared FFT exposes the concurrent tag subbands,
followed by complex multi-bin correction and parallel audio recovery.}
\label{fig:system_overview}
\end{figure}

Figure~\ref{fig:system_overview} summarizes the end-to-end signal flow.  Tag A
and Tag B map Audio A and Audio B through microphone--voltage-controlled oscillator (VCO)--RF-switch paths onto
uncertain FM subcarriers $f_1$ and $f_2$.  The Tx emits a shared single tone;
the backscattered tag signals superpose in the wideband Rx capture.  One shared
FFT per frame simultaneously exposes all assigned subbands.  The Rx then
applies subband-local complex multi-bin correction and reconstructs one
low-rate FM waveform for each tag.
\sys contains a powered Tx, a powered Rx, and multiple distributed tags.
The Tx emits a continuous RF tone shared by all tags.
Each tag places a microphone near one participant, conditions the microphone voltage, maps that voltage to an FM subcarrier, and toggles an RF switch to change antenna impedance.
The Rx samples a band wide enough to contain all assigned subcarriers.
The Rx, rather than the tags, performs peak detection, channelization, FM demodulation, and audio post-processing.

The Tx and Rx may be placed separately, so every result must specify the
distance pair $(d_1,d_2)$ and the placement geometry.
All tags reflect the same Tx carrier but contribute different frequency offsets.
No inter-tag message exchange is required during a capture; assigned subbands
and tag labels are commissioned beforehand, while the actual oscillator center
within each subband remains uncertain.
This produces a tag-bound channel identity.
It does not identify a wearer unless the deployment records which person received which tag.

\vspace{-2mm}
\begin{figure}[t]
\centering
\includegraphics[width=0.90\linewidth]{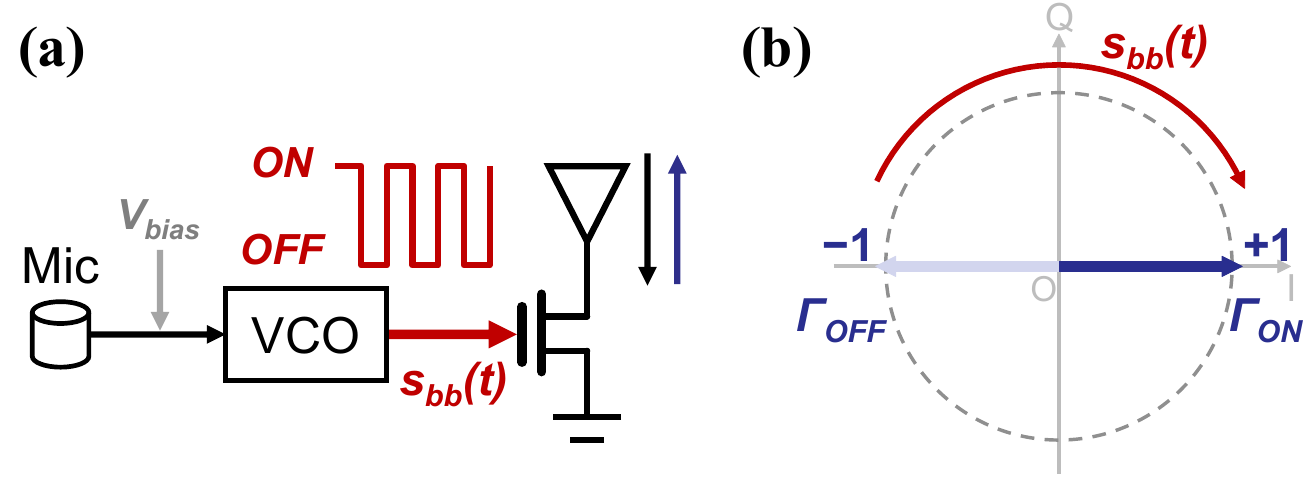}
\caption{Per-tag VCO control and ideal two-state reflection model.}
\Description{Panel a shows microphone audio AC coupled onto a DC bias and fed
to a VCO whose square-wave output drives the RF switch. Panel b shows the
ideal grounded and open reflection states at minus one and plus one on the I/Q
axis, with the baseband switching waveform alternating between them.}
\label{fig:tag_signal_model_states}
\end{figure}

\subsubsection{Tag Signal Model}
\vspace{-1mm}

Figure~\ref{fig:tag_signal_model_states}(a) zooms in on one tag.  The
microphone and amplifier produce an alternating-current (AC) audio voltage $v_{a,i}(t)$, which is
coupled onto a static direct-current (DC) bias $V_{\mathrm{bias},i}$ at the VCO control node:
\begin{equation}
v_{c,i}(t)=V_{\mathrm{bias},i}+v_{a,i}(t).
\label{eq:vco_control_voltage}
\end{equation}
The DC bias sets the designed subcarrier center $f_{i,0}$, while the audio AC
term produces frequency deviation.  The instantaneous switching frequency and
phase are
\begin{equation}
f_i(t)=f_{i,0}+K_{\mathrm{VCO},i}v_{a,i}(t),
\qquad
\phi_i(t)=2\pi\int_0^t f_i(\tau)\,d\tau,
\label{eq:tag_fm}
\end{equation}
where $f_{i,0}$ is the designed center and $K_{\mathrm{VCO},i}$ is the VCO
sensitivity.  Section~\ref{sec:design:fdma} later introduces the oscillator
drift that makes the realized subcarrier uncertain.

The VCO outputs the square-wave switching signal
\begin{equation}
s_{\mathrm{bb},i}(t)=\operatorname{sgn}\!\left(\cos\phi_i(t)\right)
\in\{-1,+1\}.
\label{eq:sbb_switching}
\end{equation}
This signal drives the RF switch between grounded and open antenna-load states.
Under the ideal short/open model, a high control level turns the switch on and
grounds the antenna load, giving $\Gamma=-1$ at in-phase/quadrature (I/Q) coordinate $(-1,0)$; a low
level turns the switch off and gives the open-load state $\Gamma=+1$ at
$(+1,0)$.  Thus, the control-to-reflection mapping includes a $\pi$ phase
change.  Substituting Eq.~\ref{eq:tag_fm}, the complete mapping from audio
voltage to the normalized reflection coefficient is
\begin{equation}
\begin{split}
\Gamma_i(t)
&=\exp\!\left(j\frac{\pi}{2}\left[s_{\mathrm{bb},i}(t)+1\right]\right)
=-s_{\mathrm{bb},i}(t)\\
&=-\operatorname{sgn}\!\left(\cos\!\left[2\pi f_{i,0}t
+2\pi K_{\mathrm{VCO},i}\!\int_0^t v_{a,i}(\tau)\,d\tau\right]\right).
\end{split}
\label{eq:ideal_reflection_switching}
\end{equation}

\begin{figure}[t]
\centering
\includegraphics[width=\columnwidth]{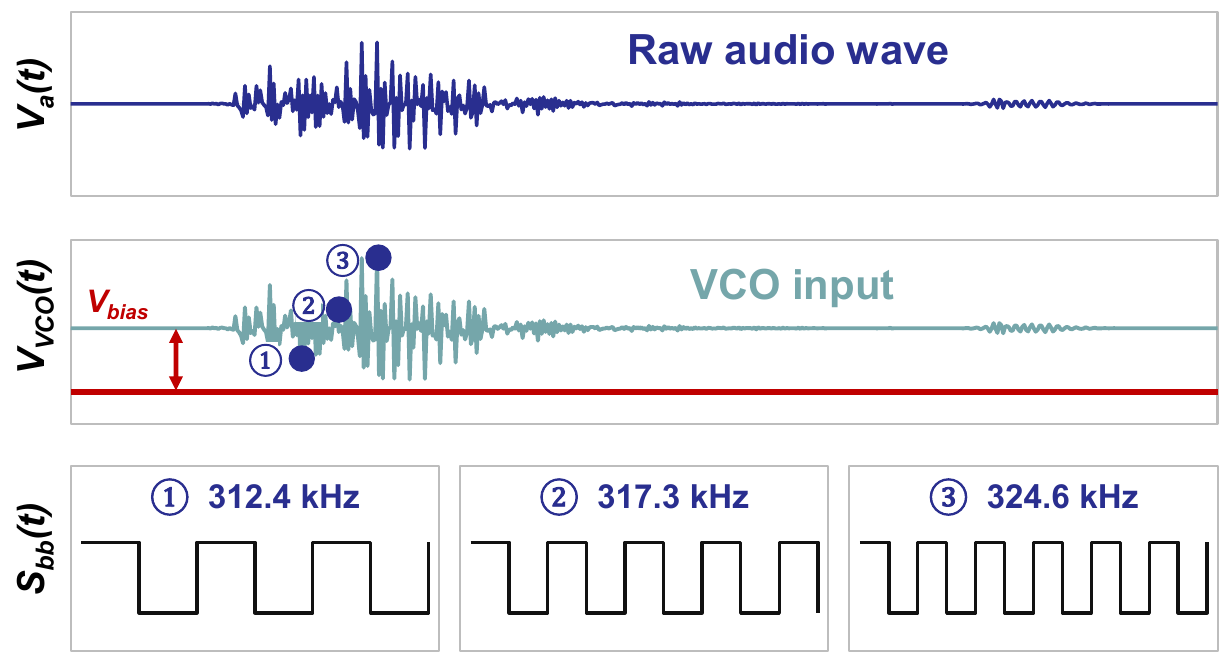}
\caption{The ``up'' command modulates switching around 315\,kHz.}
\Description{A real up-command waveform is added to the VCO bias. Three
marked control voltages produce square-wave switching examples at 312.4,
317.3, and 324.6 kilohertz.}
\label{fig:tag_signal_model_up}
\end{figure}

Figure~\ref{fig:tag_signal_model_up} instantiates this mapping with the real
Google Speech Commands ``up'' waveform.  In this example,
$V_{\mathrm{bias},i}$ places the VCO near 315\,kHz, while the audio waveform
changes its control voltage and hence the instantaneous switching rate.

The fundamental of $\Gamma_i(t)$ is proportional to
$-\cos\phi_i(t)$.  Multiplying it by the Tx tone
$x(t)=A_{\mathrm{Tx}}e^{j2\pi f_{\mathrm{Tx}}t}$ gives
\begin{equation}
x(t)\Gamma_{i,1}(t)
\propto e^{j(2\pi f_{\mathrm{Tx}}t+\phi_i(t))}
+e^{j(2\pi f_{\mathrm{Tx}}t-\phi_i(t))}.
\label{eq:tag_fm_sidebands}
\end{equation}
The two terms lie at instantaneous offsets $\pm f_i(t)$ from
$f_{\mathrm{Tx}}$.  Microphone voltage changes the VCO switching rate, so the
backscattered RF signal carries audio as an FM trajectory.  Hardware variation
later shifts this trajectory to an uncertain center within its assigned
subband.

\vspace{-2mm}
\subsection{D1: Choosing FM for the Per-Tag Audio Channel}
\label{sec:design:fm}

\subsubsection{Why FM Instead of PM and AM?}
\vspace{-1mm}
\label{sec:design:fm-choice}

We first compare AM, PM, and FM at the antenna boundary.  Suppose a tag creates
a frequency shift by alternating between a common reference state
$\Gamma_{\mathrm{ref}}=-1$ and a data state $\Gamma_{\mathrm{d}}(t)$.  The
shifted component is proportional to their separation, and its normalized
modulation efficiency is
\begin{equation}
\Delta\Gamma(t)=\Gamma_{\mathrm{d}}(t)-\Gamma_{\mathrm{ref}},
\qquad
\alpha(t)=\frac{|\Delta\Gamma(t)|^2}{4}.
\label{eq:reflection_modulation_efficiency}
\end{equation}
This common model exposes how each modulation uses the available reflection
coefficient without tying the comparison to a particular circuit.

For ideal AM, let $\Gamma_{\mathrm{d}}(t)=a(t)+j0$ move continuously along the
real axis, where $a(t)\in[-1,1]$.  The shifted magnitude is $a(t)+1$, so
$\alpha_{\mathrm{AM}}(t)=(a(t)+1)^2/4$ and vanishes when the data state
approaches the reference.  For ideal PM, let
$\Gamma_{\mathrm{d}}(t)=e^{j\psi(t)}$ traverse the unit circle.  Relative to
the same reference,
\begin{equation}
\alpha_{\mathrm{PM}}(t)
=\frac{|e^{j\psi(t)}+1|^2}{4}
=\cos^2\!\left(\frac{\psi(t)}{2}\right).
\label{eq:am_pm_efficiency}
\end{equation}

\begin{figure}[t]
\centering
\includegraphics[width=0.8\columnwidth]{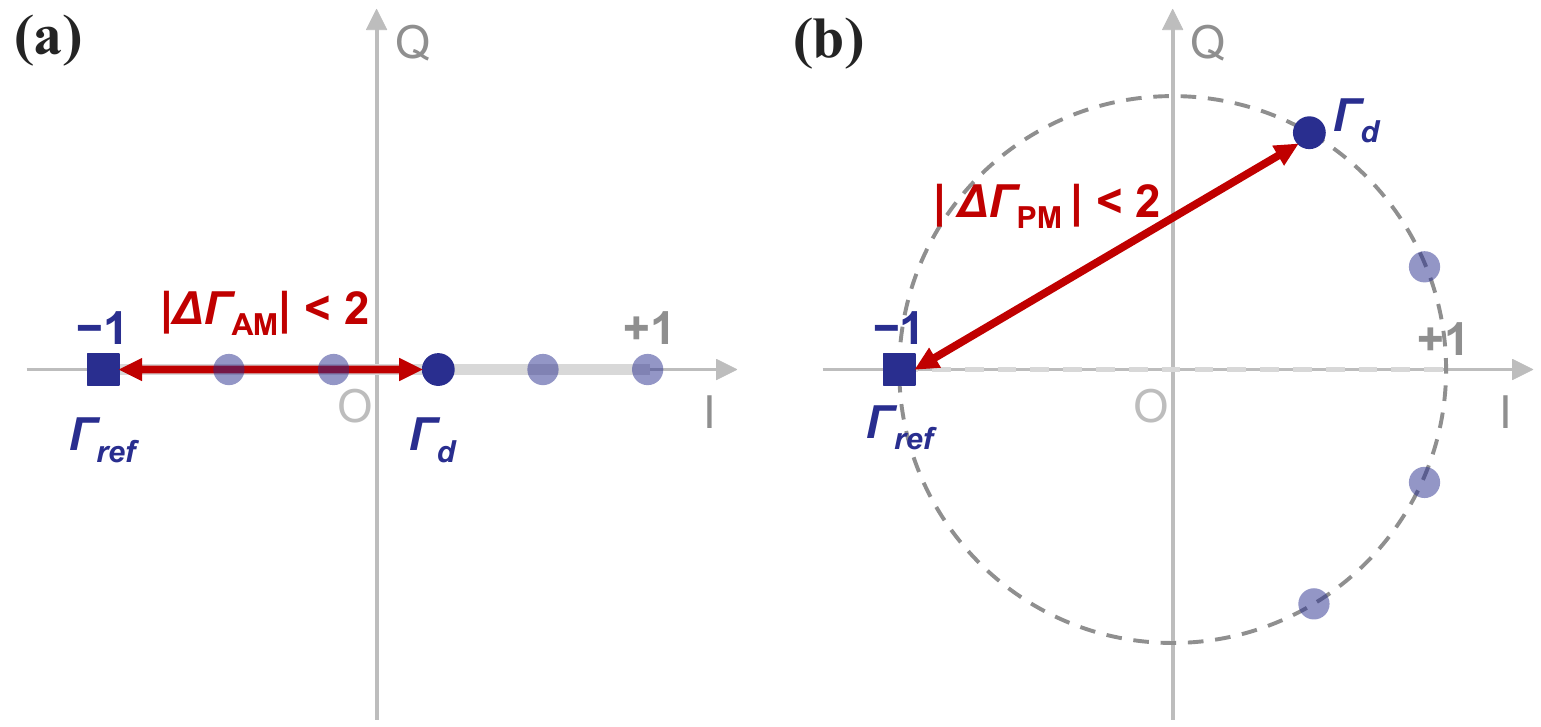}
\caption{\textbf{AM and PM cannot maintain the maximum reflection-state
separation across their modulation trajectories.}}
\Description{Panel a shows AM moving the data reflection coefficient along the
real axis, giving a state separation below two for an intermediate magnitude.
Panel b shows PM moving the data state around the unit circle, giving a chord
below the diameter for an intermediate phase.}
\label{fig:am-pm-reflection-limitation}
\end{figure}

Figure~\ref{fig:am-pm-reflection-limitation}(a) illustrates AM magnitude
variation: moving $\Gamma_{\mathrm{d}}$ along the real axis makes the red
$|\Delta\Gamma_{\mathrm{AM}}|$ interval depend on the audio sample.  In
Fig.~\ref{fig:am-pm-reflection-limitation}(b), PM phase variation moves
$\Gamma_{\mathrm{d}}$ around the unit circle, so the corresponding chord
$|\Delta\Gamma_{\mathrm{PM}}|$ is also sample dependent.  Only the antipodal
data state uses the full distance of two.  After the unknown Tx--tag--Rx
channel scales and rotates $\Delta\Gamma(t)$, AM requires amplitude calibration
and PM requires phase calibration; both spend part of their state space below
the maximum $\alpha=1$.

In contrast, Fig.~\ref{fig:tag_signal_model_states}(b) shows that \sys fixes
the two reflection states at $-1$ and $+1$, for which $|\Delta\Gamma|=2$ and
$\alpha_{\mathrm{FM}}=1$, and places audio only in their switching rate through
Eq.~\ref{eq:tag_fm}.

\begin{figure}[t]
\centering
\begin{subfigure}[t]{0.48\columnwidth}
  \centering
  \includegraphics[width=0.92\linewidth]{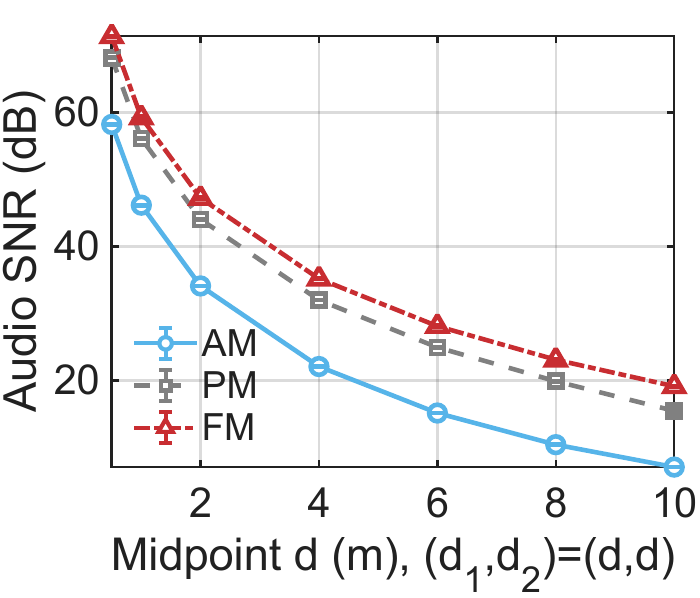}
  \caption{AM, PM, and FM.}
  \label{fig:d1-modulation:choice}
\end{subfigure}\hfill
\begin{subfigure}[t]{0.48\columnwidth}
  \includegraphics[width=\linewidth]{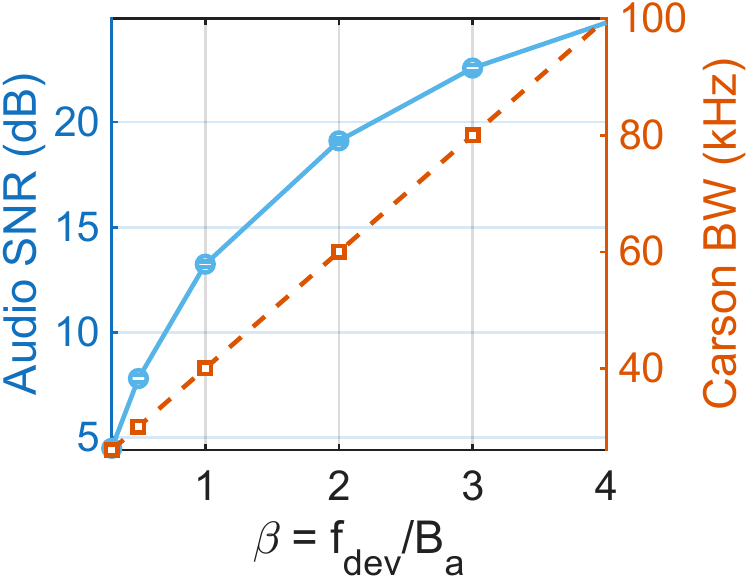}
  \caption{FM modulation index.}
  \label{fig:d1-modulation:index}
\end{subfigure}
\caption{\textbf{Modulation choice and the FM fidelity--bandwidth tradeoff
under normalized carrier-to-noise ratio (CNR).}}
\Description{Panel a compares modeled recovered audio SNR for AM, PM, and FM
under equal double-hop attenuation. Panel b shows recovered audio SNR rising
with FM modulation index while Carson bandwidth also increases.}
\label{fig:d1-modulation-study}
\end{figure}

After the Rx removes the Tx carrier and selects the positive-frequency
fundamental, tag $i$ contributes
\begin{equation}
\begin{split}
r_{i,+}(t)=&-\frac{2A_{\mathrm{Tx}}}{\pi}
\frac{\lambda^2G_{\mathrm{tag}}
\sqrt{G_{\mathrm{Tx}}G_{\mathrm{Rx}}}}
{(4\pi)^2d_1d_2}\\
&\cdot e^{-j2\pi(d_1+d_2)/\lambda}e^{j\phi_i(t)}+n_{i,+}(t),
\end{split}
\label{eq:fm_channel_model}
\end{equation}
where $\lambda$ is the RF wavelength, $G_{\mathrm{Tx}}$, $G_{\mathrm{tag}}$,
and $G_{\mathrm{Rx}}$ are antenna gains, $d_1$ and $d_2$ are the Tx--tag and
tag--Rx distances, and $n_{i,+}(t)$ is filtered receiver noise.  The expression
makes both path losses and propagation phase explicit.  In the noiseless,
quasi-static case,
\begin{equation}
\frac{1}{2\pi}\frac{d}{dt}\arg r_{i,+}(t)=f_i(t),
\label{eq:fm_channel_invariance}
\end{equation}
because the channel-dependent amplitude and phase remain constant over an
audio capture.  FM thus preserves its ideal audio trajectory under a static
complex channel, although double path loss can still push reception below the
FM threshold.

Figure~\ref{fig:d1-modulation-study}(a) applies this comparison to the same
speech waveform and receiver pipeline for all three schemes.  The model uses
identical double-hop attenuation, complex receiver noise, random seeds, delay
alignment, and one affine gain/DC calibration.  The horizontal axis sets
$(d_1,d_2)=(d,d)$ and scales the normalized CNR with the double-hop path.  It is
not calibrated to measured RF-input CNR and therefore shows relative
modulation behavior rather than an absolute measured range curve.  FM retains
the highest recovered audio SNR because its antipodal states maintain
$|\Delta\Gamma|=2$; PM generally exceeds AM, but both traverse states with
lower modulation efficiency.

\vspace{-2mm}
\subsubsection{Impact of the FM Modulation Index}
\label{sec:design:fm-index}
\vspace{-1mm}

The remaining D1 choice is the FM modulation index.  Let
$V_{a,i}^{\mathrm{pk}}$ be the peak audio voltage and $B_{a,i}$ the highest
audio frequency to preserve.  The peak deviation and modulation index are
\begin{equation}
f_{\mathrm{dev},i}=|K_{\mathrm{VCO},i}|V_{a,i}^{\mathrm{pk}},
\qquad
\beta_i=\frac{f_{\mathrm{dev},i}}{B_{a,i}}.
\label{eq:fm_peak_deviation}
\end{equation}
Above the FM threshold, a larger $\beta_i$ spreads the microphone waveform over
a wider frequency excursion and improves its separation from oscillator and
Rx frequency noise.  The classical FM gain consequently increases with
$\beta_i$, but Carson's rule gives the corresponding occupied bandwidth
\begin{equation}
B_i\approx2(f_{\mathrm{dev},i}+B_{a,i})
=2B_{a,i}(\beta_i+1).
\label{eq:fm_bandwidth}
\end{equation}
Fig.~\ref{fig:d1-modulation-study}(b) shows this tradeoff at the normalized
$(d_1,d_2)=(10,10)$\,m operating point.  The mean audio SNR rises from about
$4.5$\,dB at $\beta_i=0.3$ to $24.7$\,dB at $\beta_i=4$.  Over the same sweep,
the Carson bandwidth grows from $26$ to $100$\,kHz.  The corresponding
programmed full tuning spans are $6$--$80$\,kHz when the peak deviation is half
of the symmetric span.  Curves report means and error bars report standard
deviations across 40 independent noise trials.  This result favors selecting
the fidelity knee rather than maximizing $\beta_i$ without regard to per-tag
bandwidth.

Increasing $|K_{\mathrm{VCO},i}|$ therefore improves fidelity but consumes more
spectrum and ultimately reduces the number of concurrent tags.  The ideal
linear mapping is local to $V_{\mathrm{bias},i}$; gain variation and
transfer-function curvature additionally require sensitivity calibration and
can introduce distortion.

An LTC6990 realizes this design in our prototype~\cite{ltc6990datasheet}.
Section~\ref{sec:implementation} gives its resistor mapping, and
Section~\ref{sec:eval:kvco} selects the operating point across multiple tuning
spans.

\vspace{-2mm}
\subsection{D2: Subcarrier Choice for FDMA}
\label{sec:design:fdma}
\vspace{-1mm}

Now we consider subcarrier placement. Each physical tag receives a nominal center $f_{i,0}$, while oscillator drift makes its realized center $f_{i,0}+\Delta f_i(t)$.

\begin{figure}[t]
\centering
\includegraphics[width=\linewidth]{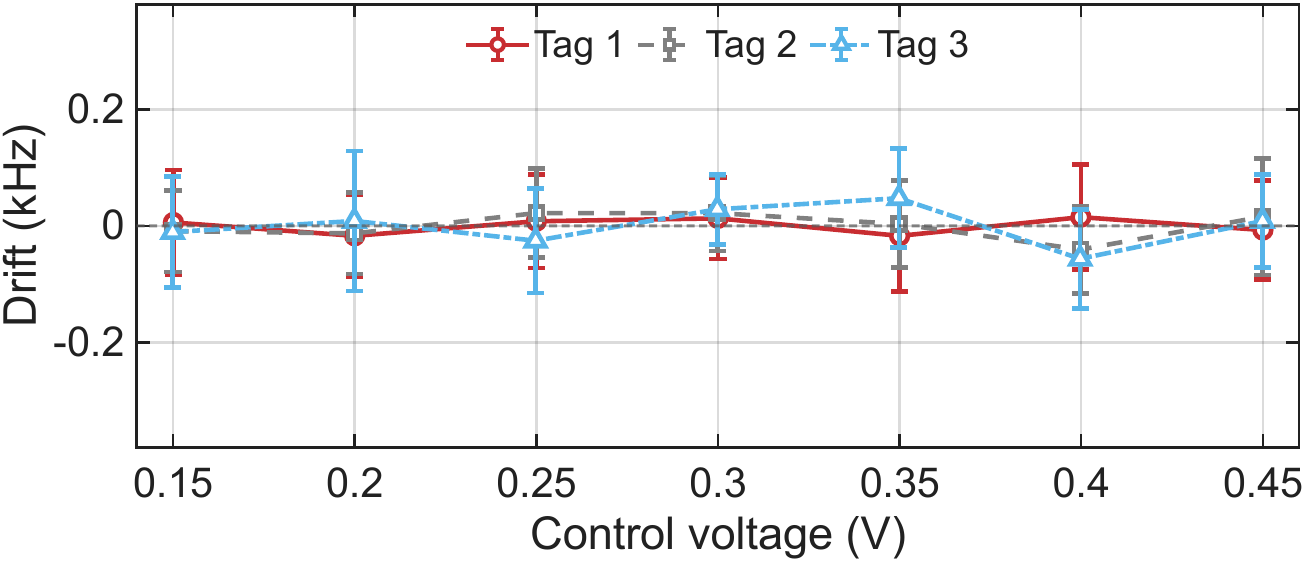}
\captionsetup{skip=3pt}
\caption{Short-term frequency drift of three LTC6990 configurations.}
\Description{Measured drift as a function of control voltage for three tags. Error bars show the observed frequency intervals.}
\label{fig:vco_drift}
\end{figure}

Figure~\ref{fig:vco_drift} shows three LTC6990 configurations over a 0.15--0.45\,V control range. Markers show residuals from a linear center fit; error bars span the observed frequency interval at each voltage.

The tags show residual root-mean-square (RMS) values of 13, 21, and 32\,Hz and pointwise drift intervals of 0.12--0.24\,kHz. The active subcarrier therefore occupies a finite, time-varying interval inside its assigned subband.

The first subcarrier constraint is to separate the desired fundamental from the tag's own switching harmonics. Using the ideal two-state reflection coefficient in Eq.~\ref{eq:ideal_reflection_switching},
\[
\Gamma_i(t)=-\frac{4}{\pi}\left(\cos\phi_i(t)
-\frac{1}{3}\cos3\phi_i(t)+\frac{1}{5}\cos5\phi_i(t)-\cdots\right).
\]
These are switching harmonics rather than ordinary audio distortion harmonics.
The $q$th odd term follows $\pm qf_i(t)$ around RF offsets
$\pm qf_{i,0}$ and carries the same microphone waveform with peak deviation
approximately $qf_{\mathrm{dev},i}$; the $q=3$ and $q=5$ terms are not audio
components at $3f_{\mathrm{audio}}$ and $5f_{\mathrm{audio}}$.

Under Carson's rule, the fundamental has half-width $B_i/2$ from
Eq.~\ref{eq:fm_bandwidth}, and hence upper edge $f_{i,0}+B_i/2$.
The nearest switching harmonic is $q=3$, whose lower edge is
$3f_{i,0}-3f_{\mathrm{dev},i}-B_{a,i}$.  Requiring these edges to remain
disjoint gives the minimum center frequency
\begin{equation}
f_{i,0}>2f_{\mathrm{dev},i}+B_{a,i}.
\label{eq:switching_harmonic_separation}
\end{equation}

\begin{figure}[t]
\centering
\begin{subfigure}[t]{0.48\columnwidth}
  \includegraphics[width=\linewidth]{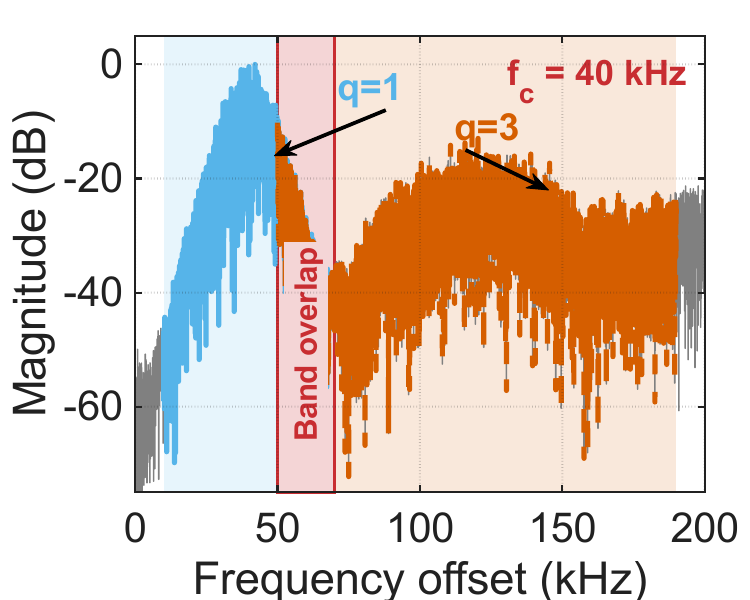}
  \caption{Insufficient subcarrier.}
  \label{fig:switching-harmonics:overlap}
\end{subfigure}\hfill
\begin{subfigure}[t]{0.48\columnwidth}
  \includegraphics[width=\linewidth]{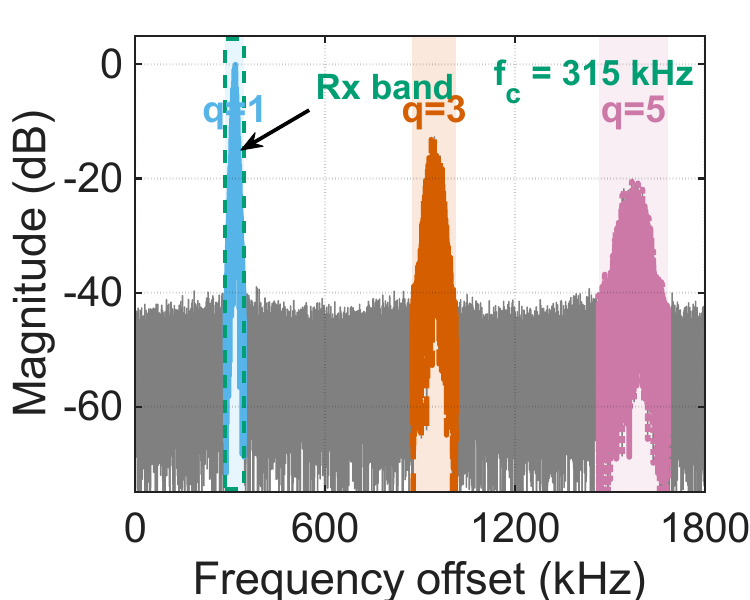}
  \caption{Sufficient subcarrier.}
  \label{fig:switching-harmonics:separated}
\end{subfigure}
\caption{\textbf{Subcarrier frequency determines the spectral overlap between
the FM fundamental and switching harmonics.}}
\Description{Two spectra compare switching harmonics. At a 40-kilohertz
subcarrier, the first and third harmonic bands overlap. At a 315-kilohertz
subcarrier, the first, third, and fifth harmonic bands are separated, and the
receiver selects the first harmonic.}
\label{fig:switching-harmonic-separation}
\end{figure}

To illustrate this lower bound, we suppose $B_a=10$\,kHz and
$f_{\mathrm{dev}}=20$\,kHz and use the same audio waveform in both panels of
Fig.~\ref{fig:switching-harmonic-separation}.  The colored curves show the
finite-duration Hann-windowed spectra, while the shaded regions mark the
corresponding Carson-rule bandwidths.  At $f_c=40$\,kHz, the $q=1$ band spans
$[10,70]$\,kHz and the $q=3$ band spans $[50,190]$\,kHz, causing the marked
$[50,70]$\,kHz overlap.  Raising the center to $f_c=315$\,kHz moves the
$q=1$, $q=3$, and $q=5$ bands to $[285,345]$, $[875,1015]$, and
$[1465,1685]$\,kHz, respectively.  The bias does not suppress the harmonics;
it carries them away from the desired channel so that the Rx can retain the
fundamental through channel filtering or FFT-bin selection.

The second constraint separates different tags.  Let $\Delta f_i^{\max}$
bound the observed center-frequency drift and let $G_{ij}$ cover receiver
filter transitions and residual leakage.  Adjacent tags $i$ and $j$ require
\begin{equation}
|f_{i,0}-f_{j,0}| > \frac{B_i+B_j}{2}
+\Delta f_i^{\max}+\Delta f_j^{\max}+G_{ij}.
\label{eq:fdma_separation}
\end{equation}
Carson's rule supplies a first-order $B_i$, but cannot by itself select the
practical inter-tag interval: oscillator jitter, center drift, VCO nonlinearity,
and receiver filtering determine the measured containment bandwidth and
adjacent-channel leakage.  The final spacing must therefore be chosen from
measured spectral occupancy and verified with concurrently recovered audio.

We instantiate this rule after commissioning, when the Rx has measured each
realized center.  For the 5\,kHz speech passband used in our spacing test, each
channel retains an 8\,kHz half-width around its measured peak.  Reserving an
additional 2\,kHz between adjacent filter edges gives a measured-center spacing
budget of $2\times8+2=18$\,kHz.  Nominal centers must still absorb the observed
VCO drift in Eq.~\ref{eq:fdma_separation}; the Rx therefore plans
nominal subbands conservatively and then tracks the realized peaks.  We validate
the 18\,kHz measured-center budget in Section~\ref{sec:eval:concurrency}.

FDMA moves coordination from run time to commissioning.  The deployment
measures each tag's center, assigns non-overlapping subbands within the Rx
capture band, and stores the tag--channel mapping.  During recording,
independent tags can reflect simultaneously without carrier sensing or a
tag-to-tag clock.  The cost is reserved spectrum when a participant is silent
and guard space for center drift.

\vspace{-2mm}
\subsection{D3: Rx-Side Parallel Audio Recovery}
\label{sec:design:receiver}
\vspace{-1mm}

\begin{figure*}[t]
\centering
\includegraphics[width=0.98\textwidth]{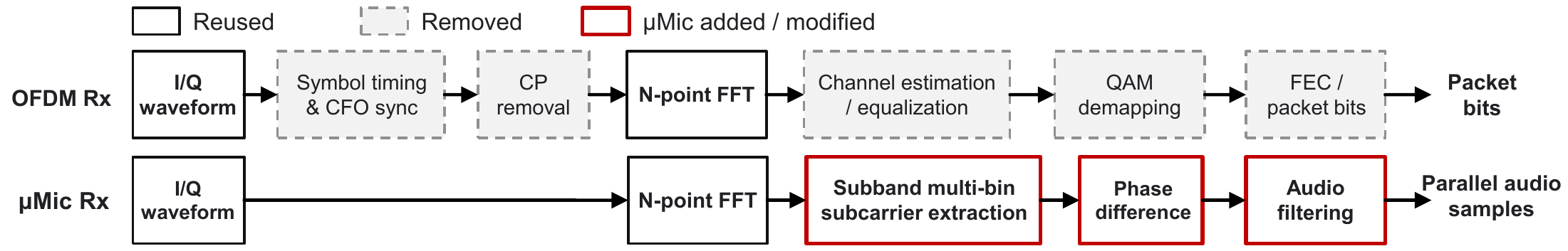}
\caption{\textbf{\sys reuses the OFDM FFT front end but replaces packet
decoding with parallel FM audio recovery.}}
\Description{Two horizontally aligned receiver pipelines.  The upper OFDM
receiver processes an I/Q waveform through synchronization, cyclic-prefix
removal, FFT, equalization, QAM demapping, and packet decoding.  The lower
muMic receiver processes an I/Q waveform through an FFT, subband multi-bin
subcarrier extraction, phase-difference FM demodulation, and audio filtering
to output parallel audio samples.}
\label{fig:ofdm-vs-mumic-rx-flow}
\end{figure*}

D3 adopts a shared FFT architecture for parallel audio recovery, following a
signal flow analogous to OFDM demodulation.  The Rx records complex baseband at
sample rate $f_s$, spanning all assigned tag subbands.  For frame $m$, a
length-$N$ windowed FFT with hop $H$ computes
\begin{equation}
X_m[k]=\sum_{\ell=0}^{N-1}r[mH+\ell]w[\ell]e^{-j2\pi k\ell/N},
\label{eq:fft_parallel_ddc}
\end{equation}
where $r[n]$ is the wideband Rx sequence, $w[n]$ is the analysis window, the
centered bin index is $k=-N/2,\ldots,N/2-1$, and $f_k=kf_s/N$.  The transform is
computed once per frame for the complete wideband input and simultaneously
exposes the complex spectral coefficients of all assigned tag subbands.  The
shared FFT removes the need to instantiate full-rate digital downconversion
separately for every tag.

Figure~\ref{fig:ofdm-vs-mumic-rx-flow} contrasts the \sys receive path with a
conventional OFDM receiver. Both apply an $N$-point FFT to a complex I/Q waveform. OFDM adds symbol-timing and carrier-frequency-offset (CFO) synchronization, cyclic-prefix (CP) removal, channel equalization, quadrature amplitude modulation (QAM) demapping, and forward-error-correction (FEC) decoding. \sys recovers neither OFDM symbols nor packet bits.

Instead, each assigned tag subband enters a multi-bin subcarrier-extraction
stage.  This stage locates the realized uncertain subcarrier, selects the
neighboring complex coefficients containing its FM trajectory, synthesizes a
low-rate complex sequence, and removes residual off-grid center-frequency
error.  The following phase-difference FM discriminator recovers instantaneous
frequency, after which tag-specific scaling and audio filtering produce
parallel audio samples.  The shared FFT is computed once for the complete
wideband waveform; only the subband-local extraction and FM/audio stages scale
with the number of recovered tags.

For tag $i$, the Rx searches only its assigned subband to locate the realized
oscillator center.  Because this center generally falls between FFT bins and
the FM waveform occupies multiple neighboring coefficients, the Rx applies
complex multi-bin correction over a local bin set $\mathcal{K}_i$:
\begin{equation}
Y_{i,m}[k]=M_i[k]X_m[k],
\qquad k\in\mathcal{K}_i,
\label{eq:multibin_extraction}
\end{equation}
where $M_i[k]$ provides a smooth passband and transition around the detected
center.  The correction preserves the selected coefficients' complex phase,
accounts for the offset between the realized center and the FFT grid, and
produces the low-rate complex samples required by the FM discriminator.

The Rx neither reconstructs a full-rate waveform separately for every tag nor
performs a full $N$-point inverse transform per tag.  Instead, only the
$W=|\mathcal{K}_i|$ selected coefficients contribute to the low-rate sequence
$z_i[q]$.  A continuous low-rate correction removes the remaining offset
between the synthesized channel and zero frequency.  Let
$f_{\mathrm{ch},i}$ denote the sample rate of $z_i[q]$.  The phase-difference
discriminator estimates
\begin{equation}
\widehat f_i[q]
=\frac{f_{\mathrm{ch},i}}{2\pi}
\angle\!\left(z_i[q]z_i^{*}[q-1]\right).
\label{eq:phase_difference}
\end{equation}
Removing the residual center and applying the tag-specific FM scale converts
$\widehat f_i[q]$ to an audio waveform.  Subsequent processing suppresses
out-of-band components and resamples the recovered stream when required by the
downstream audio pipeline.  Fixed-bin magnitude is retained only as an
amplitude diagnostic and is not used for FM waveform recovery.

The wideband FFT is shared by all tags; only the $W\ll N$ local coefficients,
residual correction, and low-rate FM/audio processing are replicated per
stream.  This organization removes full-rate per-tag digital downconversion
while preserving independent audio recovery from concurrently active tags.
It also keeps the expensive processing at the Rx, removing an active RF carrier
generator, ADC, codec, and packetizer from the tag signal path.

\vspace{-2mm}
\section{Hardware Implementation}
\label{sec:implementation}

\subsection{Reader Hardware}
\vspace{-1mm}

The reader uses USRP B210 transmit and receive chains.  Unless explicitly
stated otherwise, all experiments use the following RF configuration: the Tx
emits a continuous tone at $f_{\mathrm{Tx}}=920$\,MHz, the Rx is centered at
$f_{\mathrm{Rx}}=921.2$\,MHz, and the receiver samples complex baseband at
2\,MS/s.  The Tx and Rx gain settings are 86 and 5, respectively.  We use no
power amplifier, and the Tx output power is 16.6\,dBm.  The Tx, Rx, and tag
each use a standard dipole antenna with approximately 2\,dBi gain.

\vspace{-2mm}
\subsection{Tag Hardware}
\vspace{-1mm}

\begin{figure}[t]
\centering
\includegraphics[width=0.8\columnwidth]{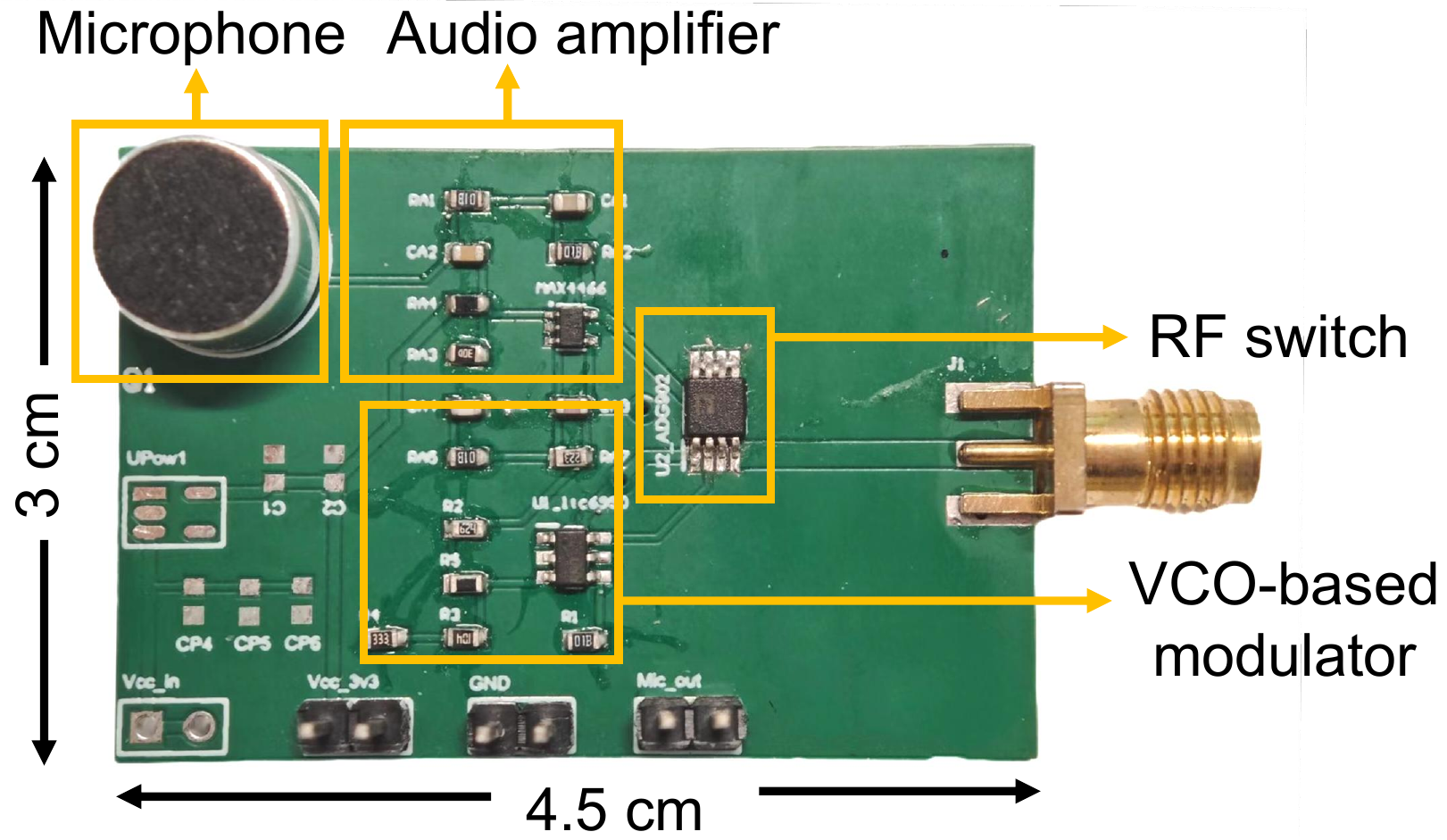}
\caption{\textbf{\sys tag hardware.}}
\Description{A 4.5 by 3 cm tag with an electret microphone, audio amplifier, VCO-based modulator, and RF switch.}
\label{fig:tag_hardware}
\end{figure}

Figure~\ref{fig:tag_hardware} shows the 4.5\,cm $\times$ 3\,cm, two-layer COTS
PCB.  The tag uses a CMA-4544PF-W electret microphone~\cite{cma4544pfw}, a
MAX4466 audio amplifier~\cite{max4466datasheet}, an LTC6990-based FM
modulator~\cite{ltc6990datasheet}, an ADG902 reflective RF
switch~\cite{adg902datasheet}, and a 900\,MHz-band dipole antenna.

The ten nominal FM centers are 307.1, 368.9, 434.0, 495.2, 564.5, 633.2,
678.9, 720.0, 776.7, and 818.4\,kHz.  The 40\,kHz-span setting uses
$R_{\mathrm{VCO}}=750$\,k$\Omega$.

The assembled PCB consumes $544\,\mu\mathrm{W}$ in continuous operation: $292\,\mu\mathrm{W}$ for the microphone and audio amplifier and $252\,\mu\mathrm{W}$ for the discrete FM modulation path.

\textbf{Low cost.}  At volume, we estimate a board-level cost of
\$4.4--\$6.6 per tag, including the two-layer PCB, microphone and active
devices, passives and connectors, and surface-mount technology (SMT) assembly. The \$427 four-device DJI Mic~3 bundle is roughly \$107 per device, suggesting a potential 16--24$\times$ unit-cost advantage for \sys at volume~\cite{djiMic3Store2026}.

\vspace{-2mm}
\subsection{IC Design}
\vspace{-1mm}

We design an IC for the tag's frequency-modulation and switch-drive
path.
The core uses a five-stage current-starved ring oscillator followed by two
CMOS inverters that drive the RF-switch gate.
A static control bias establishes the nominal tag subcarrier, and the
conditioned microphone voltage perturbs this control to produce FM.
To expose the output-load assumption, the simulation places 100\,fF at the
driver output; this value is a simulation load, not a measured capacitance of
the present discrete tag.

We perform transistor-level, pre-layout transient simulation with the
open-source SKY130 1.8-V device models~\cite{skywater2020sky130} and
ngspice~\cite{ngspice2026} at 27$^\circ$C.
At the TT, SS, and FF process corners, we trim the DC control bias separately
to the configured low, middle, and high subcarriers (307.1, 564.5, and
818.4\,kHz); all nine simulated frequencies are within 0.5\% of their target.
At TT, the VCO-plus-driver core consumes 1.214, 1.911, and 2.514\,$\mu$W at
these three frequencies, respectively.
Across all nine process/frequency points, simulated core power ranges from
1.012 to 2.874\,$\mu$W.

The reported IC power excludes the audio front end.  In particular, the
microphone transducer and its bias are outside the scope of this IC design.

\vspace{-1mm}
\section{Evaluation}
\label{sec:evaluation}
\vspace{-1mm}

We evaluate FM sensitivity, speech quality and downstream tasks, midpoint distance and human-body blockage, and concurrent multi-tag operation. Deterministic probes further separate perceptual degradation from frequency selectivity and nonlinear distortion.

\vspace{-1mm}
\subsection{Experimental Setup and Methodology}
\label{sec:eval:setup}
\vspace{-1mm}

\textbf{Acoustic setup.}
A fixed smartphone plays every stimulus at maximum volume.  The phone speaker
faces the tag microphone at a distance of 1\,cm.

\textbf{Direct-ADC baseline.}
To isolate distortion introduced after the microphone front end, we digitize
the same analog microphone signal before VCO modulation and backscatter
transmission at 100\,kS/s.  This same-front-end baseline
preserves the microphone and playback frequency response while removing the
VCO, RF channel, and FM Rx pipeline from the comparison.

\textbf{Stimuli.}
Our primary streaming stimuli are two 30\,s semantic readings: an English
VOA news excerpt and a Mandarin reading.  Four
independent 10\,s Mandarin and French recordings come from Google's Few-shot Learning Evaluation of Universal Representations of Speech corpus. We refer to it as FLEURS~\cite{conneau2022fleurs}. These recordings provide short multilingual speech. We also build two 10\,s keyword sequences
from a public command corpus~\cite{warden2018speech}.  They contain 28 isolated
utterances spanning eight command labels and are used only for the auxiliary
keyword-spotting experiment.  Every playback frame
contains a Zadoff--Chu synchronization marker before and after the payload.
The calibration set contains a logarithmic sweep, multitone, two-tone,
16-QAM and 64-QAM waveforms, each with a 10\,s payload.

\textbf{Alignment and metrics.}
We locate both synchronization markers, infer the sample-clock ratio from their separation, time-warp the payload to the reference length, and compensate residual constant delay, gain, and polarity. STOI measures short-time speech intelligibility on a 0--1 scale~\cite{taal2011stoi}, while ViSQOL maps perceptual similarity to predicted listening quality~\cite{hines2015visqol}. We use scale-invariant signal-to-distortion ratio (SI-SDR) to measure waveform distortion~\cite{leroux2019sdr}. Band-limited error SNR and absolute correlation provide complementary signal-fidelity diagnostics. For ASR, English word error rate (WER) counts substitutions, deletions, and insertions; Mandarin character error rate (CER) applies the same edit distance to characters. The ADC and \sys outputs are both evaluated against the same clean source, so their paired difference isolates additional distortion introduced after the microphone front end. We also report demodulated noise during reference-silent intervals and the active-to-silent RMS ratio. The FM-sensitivity sweep uses the same predeclared 100\,Hz--10\,kHz ViSQOL analysis band at every setting.

\vspace{-1mm}
\subsection{FM Sensitivity Selection}
\label{sec:eval:kvco}
\vspace{-1mm}

The sensitivity $|K_{\mathrm{VCO}}|$ determines how strongly microphone
voltage is translated into frequency deviation.  Too little deviation may
make the desired trajectory difficult to distinguish from oscillator and
Rx frequency noise, whereas excessive deviation consumes spectrum and
reduces the guard available between concurrent tags.  We therefore sweep six
programmed full-scale tuning spans---6, 10, 20, 40, 60, and 80\,kHz---over a
0--0.6\,V control range.  These spans correspond, in order, to
$|K_{\mathrm{VCO}}|$ values of $10.0$, $16.7$, $33.3$, $66.7$, $100.0$,
and $133.3$\,kHz/V.  Their nominal $R_{\mathrm{VCO}}$ values are
decreased from $5$\,M$\Omega$ to $375$\,k$\Omega$; the 40\,kHz-span
prototype setting uses $750$\,k$\Omega$.  The microphone-amplifier small-signal audio
gain was set to approximately one, and $R_{\mathrm{SET}}$ was held fixed.
Consequently, the measured carrier centers moved from 302.8 to 396.3\,kHz;
we re-estimate and remove this center for each file before demodulation.

\begin{figure}[t]
\centering
\begin{subfigure}[t]{0.48\columnwidth}
  \includegraphics[width=\linewidth]{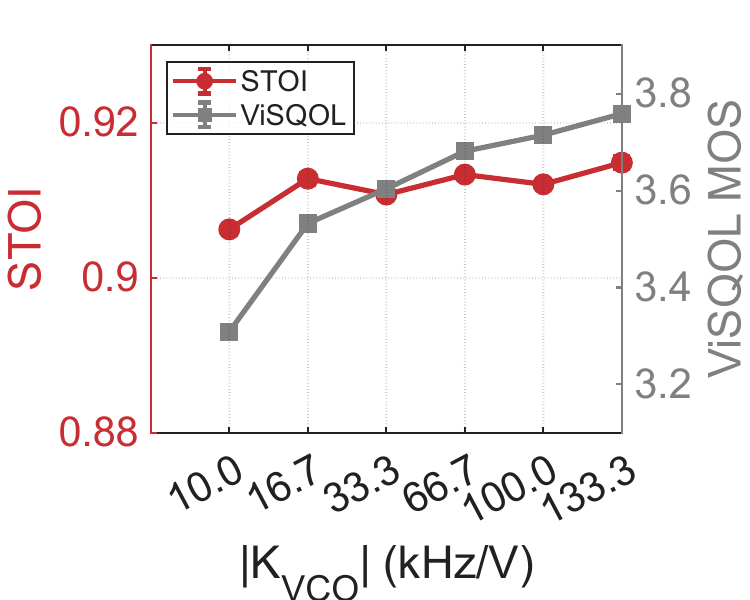}
  \caption{Speech quality.}
\end{subfigure}\hfill
\begin{subfigure}[t]{0.48\columnwidth}
  \includegraphics[width=\linewidth]{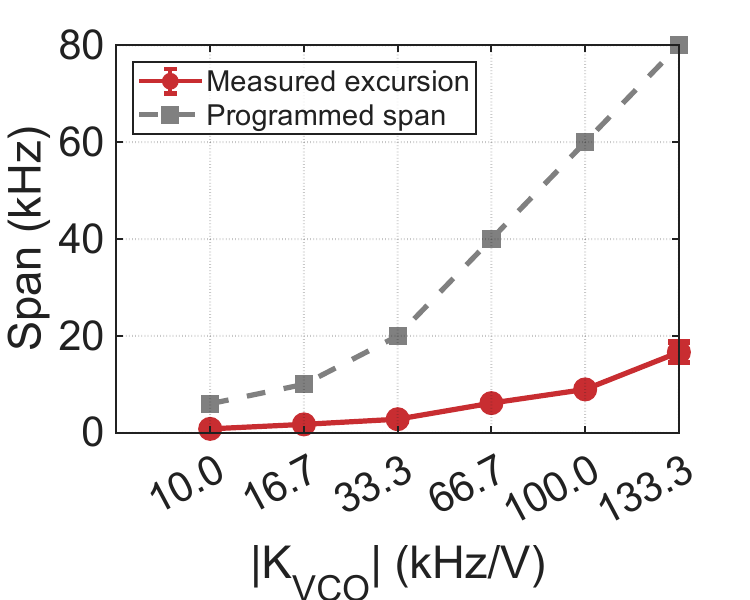}
  \caption{Frequency excursion.}
\end{subfigure}
\caption{\textbf{FM sensitivity tradeoff.}}
\Description{Speech quality and frequency excursion versus VCO sensitivity. The horizontal axes cover six programmed settings from 10.0 to 133.3 kilohertz per volt.}
\label{fig:eval:kvco}
\end{figure}

We play the same 30\,s English stimulus twice at every setting.  All 12
captures pass both synchronization markers; the two repeats are retained
rather than selecting the better take.  Fig.~\ref{fig:eval:kvco} reports
the repeat mean and range.  The final panel uses the synchronized 1st--99th
percentile span of instantaneous frequency.  This waveform-dependent
measurement is distinct from the programmed endpoint span and is therefore
the relevant spectral cost for this stimulus.

Across the entire sweep, STOI remains high at 0.906--0.915, demonstrating
consistently strong speech intelligibility even at the narrowest setting.
ViSQOL rises from 3.31 at 6\,kHz to 3.68 at 40\,kHz and peaks at 3.76---close
to 3.8---at 80\,kHz, exceeding Satori's approximately 3.6 upper end
~\cite{zou2025satori}.
Over the same 40-to-80\,kHz interval, the measured frequency excursion grows
from 6.13 to 16.63\,kHz.  The $V_C$-referred quiet noise---the silent-interval
frequency jitter divided by $|K_{\mathrm{VCO}}|$---remains within
4.5--6.1\,mV RMS across the sweep.  We therefore use the 40\,kHz programmed
span ($|K_{\mathrm{VCO}}|=66.7$\,kHz/V,
$R_{\mathrm{VCO}}=750$\,k$\Omega$) as the operating point: it reaches the
state-of-the-art perceptual-quality regime while requiring substantially less
frequency excursion than the 60--80\,kHz settings.  This measurement selects,
rather than simply maximizes, the fidelity--bandwidth knob introduced in
Section~\ref{sec:design:fm-index}.

\vspace{-1mm}
\subsection{Continuous Speech Fidelity}
\label{sec:eval:fidelity}
\vspace{-1mm}

Using the selected 40\,kHz FM setting, we next evaluate a tag centered at
776.7\,kHz.  We set $(d_1,d_2)=(0.1,0.1)$\,m and use 30\,s English and Mandarin
readings.  The ADC and backscatter paths receive matched playback content, and
we aggregate the repeated measurements for each language.

\begin{figure*}[t]
\centering
\begin{subfigure}[t]{0.24\linewidth}
  \includegraphics[width=\linewidth]{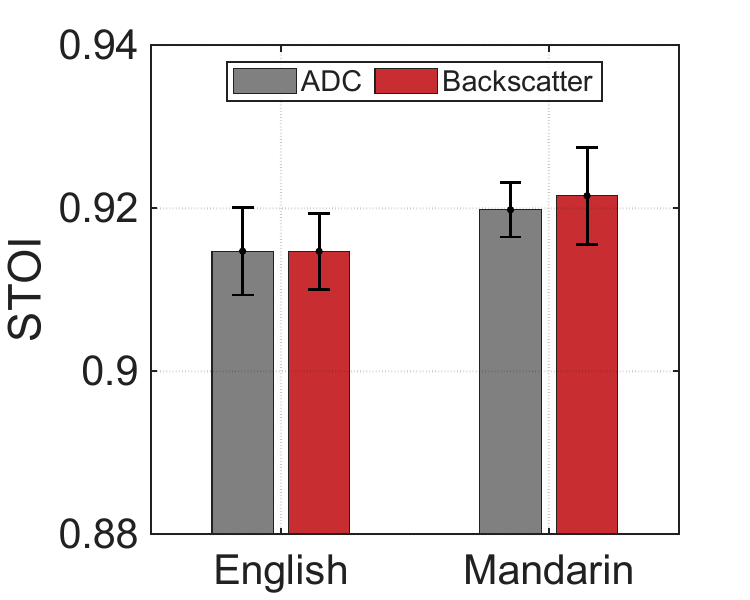}
  \caption{Speech intelligibility.}
\end{subfigure}\hfill
\begin{subfigure}[t]{0.24\linewidth}
  \includegraphics[width=\linewidth]{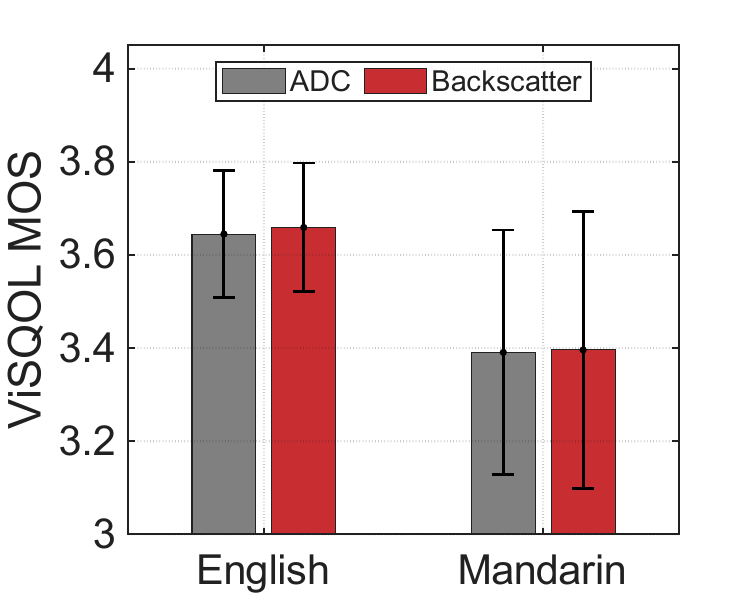}
  \caption{Perceptual quality.}
\end{subfigure}\hfill
\begin{subfigure}[t]{0.24\linewidth}
  \includegraphics[width=\linewidth]{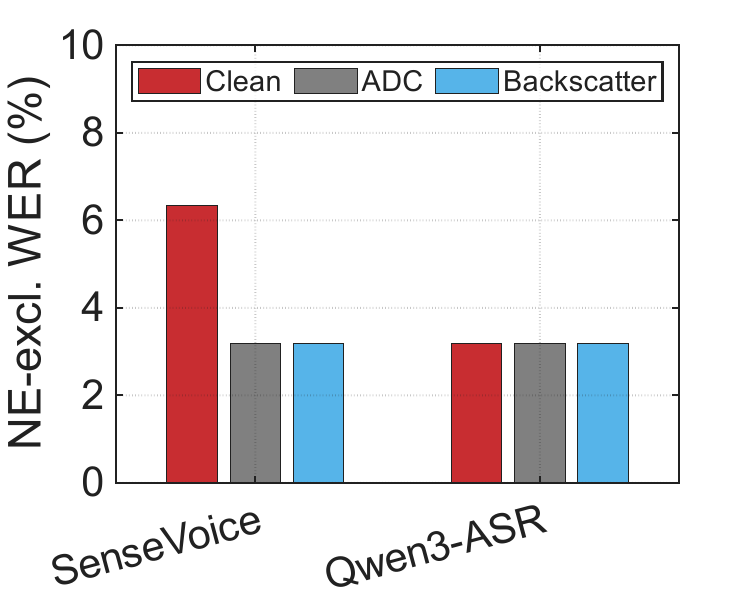}
  \caption{English \mbox{named-entity-excluded WER.}}
\end{subfigure}\hfill
\begin{subfigure}[t]{0.24\linewidth}
  \includegraphics[width=\linewidth]{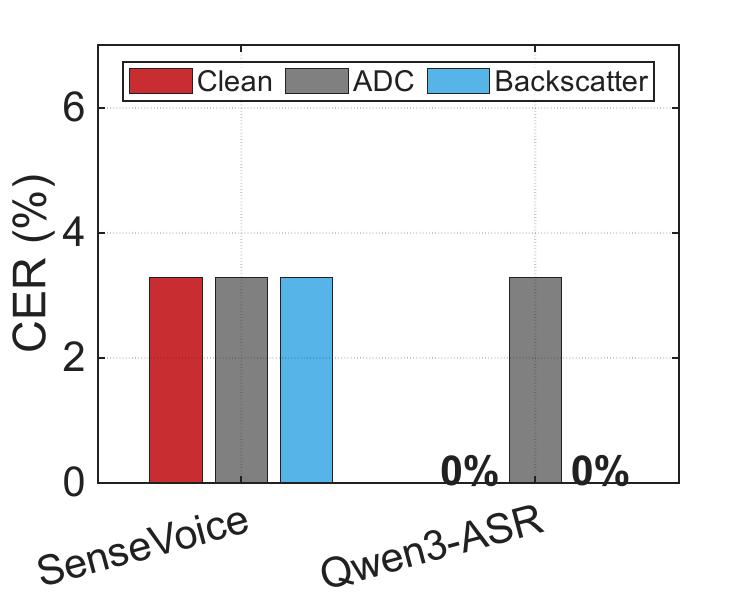}
  \caption{Mandarin ASR CER.}
\end{subfigure}
\caption{\textbf{Continuous-speech quality and ASR accuracy.}}
\Description{Paired English and Mandarin readings are compared using STOI and ViSQOL. Two further panels compare English word error rates and Mandarin character error rates for clean, ADC, and backscatter recordings.}
\label{fig:eval:continuous}
\end{figure*}

On the full readings, the ADC and \sys obtain STOI 0.914/0.914 for English
and 0.919/0.920 for Mandarin.  Their ViSQOL scores are 3.620/3.629 and
3.453/3.455, respectively.  The near-zero paired differences show that the
FM backscatter path preserves the intelligibility and perceptual quality
already delivered by the microphone front end.  Fig.~\ref{fig:eval:continuous}
reports the mean and standard deviation across repeated measurements.  The
mean absolute Backscatter--ADC difference is only 0.0012 STOI and 0.022
ViSQOL MOS.

\subsubsection{Continuous-Speech ASR Transcription}
\vspace{-1mm}

We transcribe the complete English and Mandarin readings with
SenseVoiceSmall~\cite{an2024funaudiollm} and Qwen3-ASR-0.6B~\cite{shi2026qwen3asr}.
Both models process the same full-length Clean, ADC, and Backscatter payloads
without path-specific enhancement; the English and Mandarin references contain
80 words and 61 characters, respectively.

Figure~\ref{fig:eval:continuous}(c) excludes a fixed set of 17 disclosed entity
tokens and scores the remaining 63 English words.  Both models make two errors
on ADC and Backscatter (3.175\%), giving a zero incremental RF-link penalty;
their Clean scores are 6.349\% and 3.175\%.  In panel (d), SenseVoice obtains
3.279\% Mandarin CER on all three paths, while Qwen3-ASR obtains
0.00/3.279/0.00\% on Clean/ADC/Backscatter.  Conventional English WER is
16.25/17.50/17.50\% for SenseVoice and 11.25/11.25/10.00\% for Qwen3-ASR.
Across both languages and scoring views, \sys adds no systematic ASR error
relative to the matched ADC baseline.

\subsubsection{Short Multilingual Speech}
\vspace{-1mm}

We next test two independent 10\,s French and two independent 10\,s Mandarin
FLEURS recordings.  ADC and \sys obtain STOI ranges of 0.854--0.926 and
0.851--0.922, respectively.  Across the four recordings, the mean absolute
Backscatter--ADC difference is 0.0041 STOI and 0.034 ViSQOL MOS.  This short
multilingual set therefore supports the same conclusion as the sustained
readings without conflating continuous speech with isolated commands.

\subsubsection{Auxiliary Keyword Spotting}
\vspace{-1mm}

The two English keyword sequences contain isolated Google Speech Commands
and are evaluated only as an auxiliary downstream task.  Four boundary-cut
utterances are removed, leaving 24 complete commands.  A fixed eight-class
mel-frequency cepstral coefficient (MFCC)--radial basis function (RBF) classifier trained on 2,400 clean files with a 640-file
speaker-disjoint validation set recognizes 19/24 clean, 17/24 ADC, and 16/24
backscatter commands.  Although this small playback set is only an auxiliary
check, \sys retains 16 of the 17 commands recognized after direct ADC capture,
showing that the RF path introduces only one additional command error.

\begin{figure}[t]
\centering
\begin{subfigure}[t]{0.48\columnwidth}
  \includegraphics[width=\linewidth]{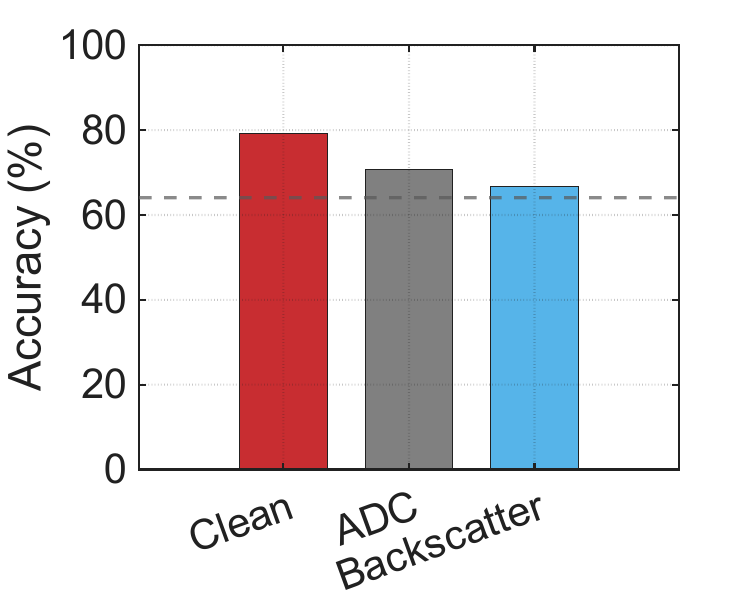}
  \caption{Overall accuracy.}
\end{subfigure}\hfill
\begin{subfigure}[t]{0.48\columnwidth}
  \includegraphics[width=\linewidth]{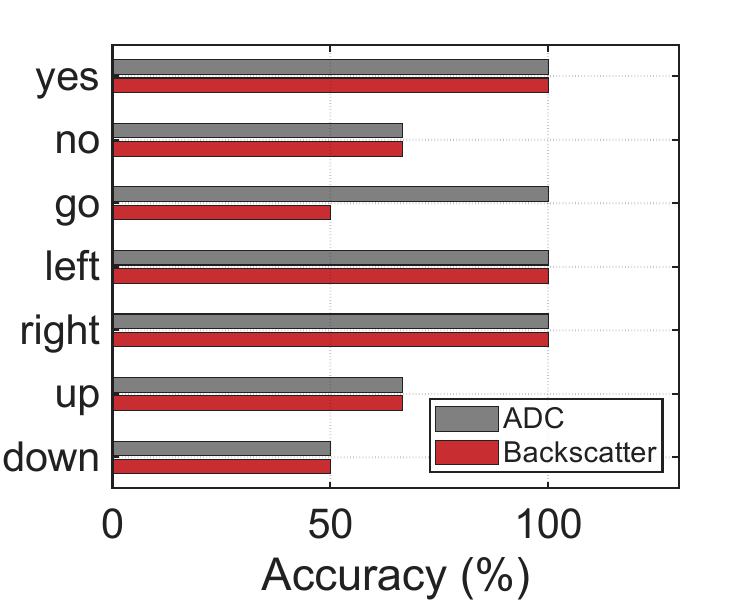}
  \caption{Per-command accuracy.}
\end{subfigure}
\caption{\textbf{Auxiliary eight-class keyword spotting.}}
\Description{Classification accuracy across eight spoken commands, with a separate panel showing per-command accuracy for the ADC and backscatter recordings.}
\label{fig:eval:commands}
\end{figure}

\begin{figure}[t]
\centering
\begin{subfigure}[t]{0.48\columnwidth}
  \includegraphics[width=\linewidth]{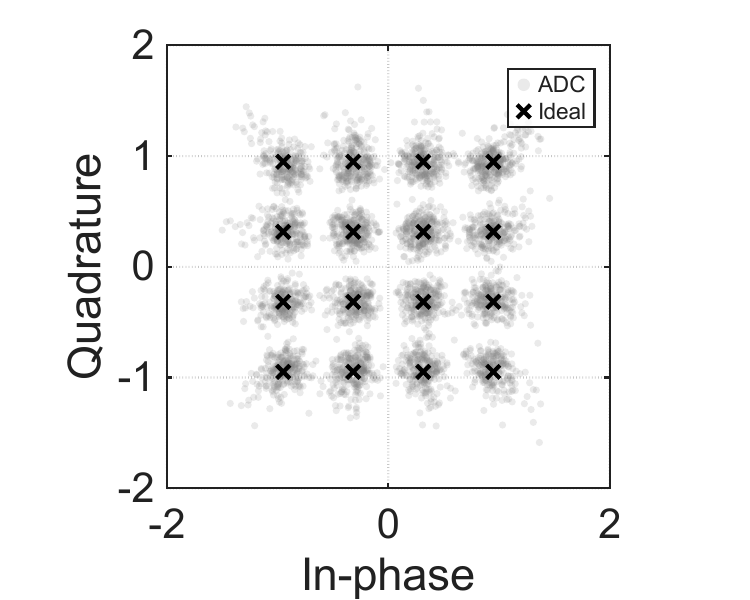}
  \caption{ADC 16-QAM.}
\end{subfigure}\hfill
\begin{subfigure}[t]{0.48\columnwidth}
  \includegraphics[width=\linewidth]{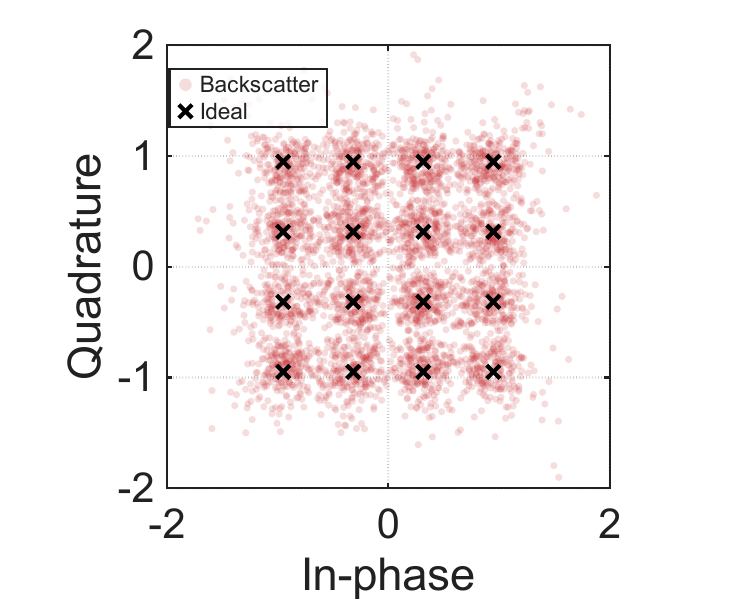}
  \caption{Backscatter 16-QAM.}
\end{subfigure}

\begin{subfigure}[t]{0.48\columnwidth}
  \includegraphics[width=\linewidth]{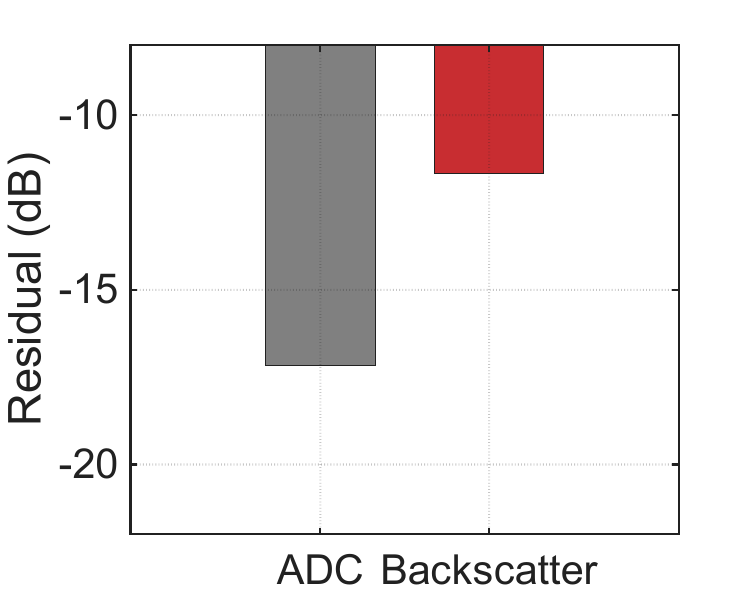}
  \caption{Multitone residual.}
\end{subfigure}\hfill
\begin{subfigure}[t]{0.48\columnwidth}
  \includegraphics[width=\linewidth]{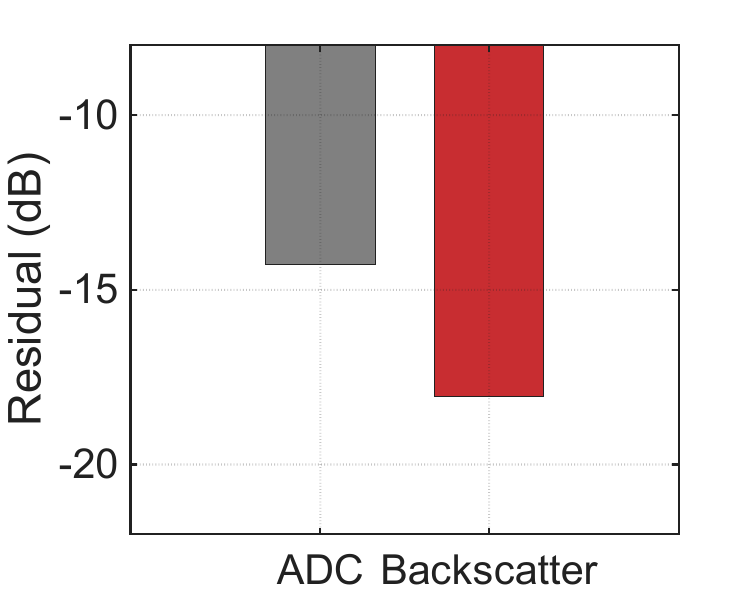}
  \caption{Two-tone residual.}
\end{subfigure}
\caption{\textbf{Signal-fidelity diagnostics.}}
\Description{Two 16-QAM constellations compare ADC and backscatter samples with ideal points. Two bar charts compare multitone and two-tone residuals.}
\label{fig:eval:diagnostics}
\end{figure}

Figure~\ref{fig:eval:diagnostics} separates speech intelligibility from signal
fidelity.  For the multitone and two-tone probes, the residual ratios
of \sys are $-11.7$ and $-18.0$\,dB, compared with $-17.2$ and
$-14.3$\,dB for the ADC. For 16-QAM, \sys attains 24.2\% error vector magnitude (EVM), or 12.32\,dB modulation error ratio (MER), compared with 16.9\% EVM and 15.42\,dB MER for the ADC. In both paths,
the integrated energy below 100\,Hz remains at least 39\,dB below the
100\,Hz--10\,kHz speech band.  Together with the speech, ASR, multilingual,
and keyword results above, these probes show that the selected FM path adds
little degradation beyond the microphone front end while preserving structured
waveforms and keeping low-frequency artifacts far below speech.

\begin{figure}[t]
\centering
\includegraphics[width=\linewidth]{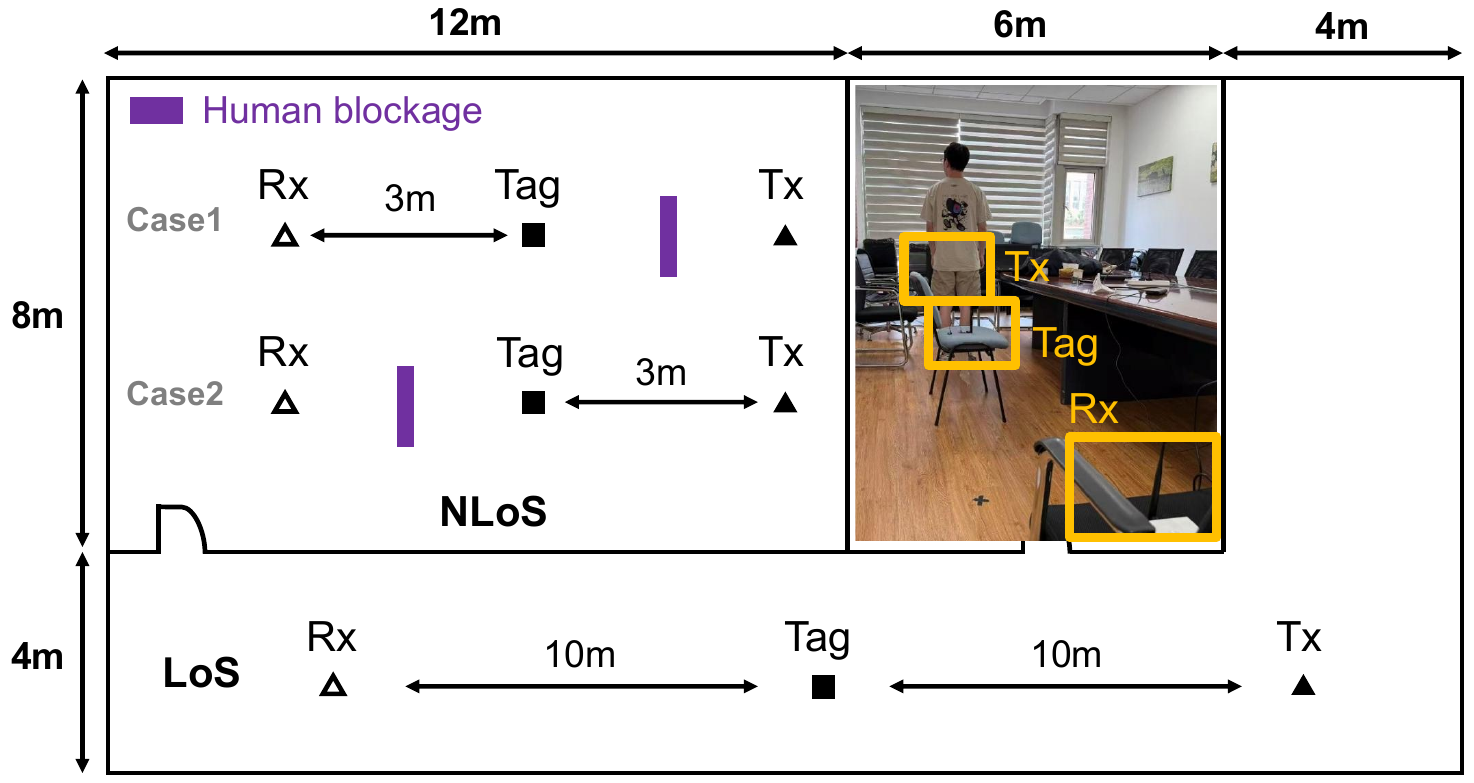}
\caption{\textbf{LoS and non-line-of-sight (NLoS) \mbox{human-blockage setups.}}}
\Description{Office floor plan and photo showing a line-of-sight path with the microphone tag at the midpoint and two placements of a person blocking the transmitter or receiver path.}
\label{fig:eval:nlos_setup}
\end{figure}

\vspace{-1mm}
\subsection{Indoor LoS Midpoint Distance}
\label{sec:eval:range}
\vspace{-1mm}

Figure~\ref{fig:eval:nlos_setup} summarizes the LoS distance path and the two
human-blockage placements evaluated below.  We denote the Tx--tag and tag--Rx
distances by $d_1$ and $d_2$, respectively.
In the indoor LoS campaign, the Tx, tag, and Rx are collinear and the tag is at
the midpoint, so $d_1=d_2=d$; we report $d$ as the \emph{midpoint distance}.
The campaign sweeps $d$
from 2 to 22\,m in 2\,m increments.  Repeated recordings of the same
English stimulus are screened using STOI, with SI-SDR as a tie breaker.  The
primary curve reports the best valid repeat, while per-capture values are
shown separately.

\begin{figure}[t]
\centering
\begin{subfigure}[t]{0.48\columnwidth}
  \includegraphics[width=\linewidth]{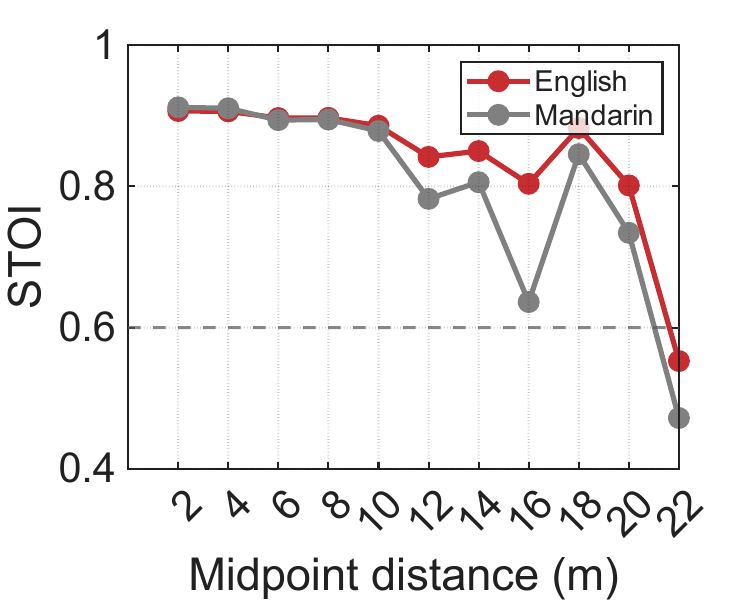}
  \caption{Intelligibility.}
\end{subfigure}\hfill
\begin{subfigure}[t]{0.48\columnwidth}
  \includegraphics[width=\linewidth]{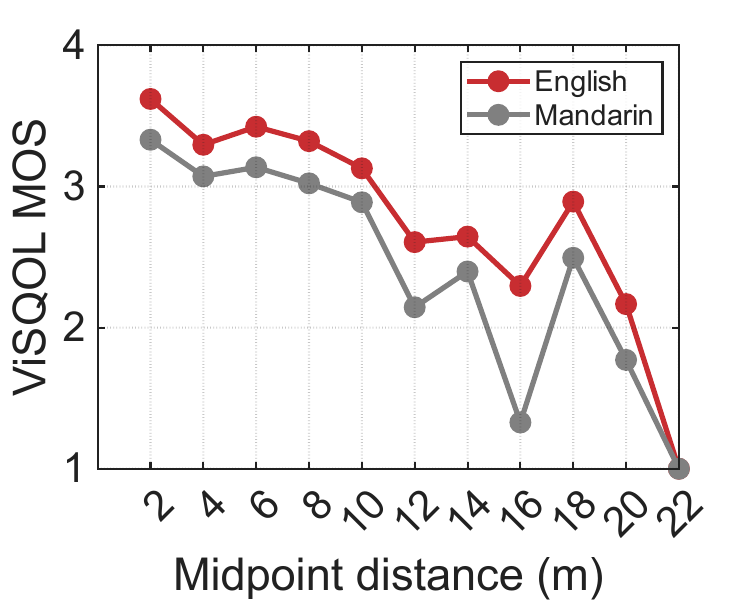}
  \caption{Perceptual quality.}
\end{subfigure}
\caption{\textbf{Recovered quality versus LoS midpoint distance.}}
\Description{English and Mandarin intelligibility and perceptual quality versus midpoint distance. Both languages show a sharp loss of intelligibility between 20 and 22 meters.}
\label{fig:eval:distance}
\end{figure}

Figure~\ref{fig:eval:distance} shows that English and Mandarin STOI remain
approximately 0.88--0.91 through $d=10$\,m.  At $d=20$\,m, the selected
English and Mandarin recordings still achieve STOI 0.801 and 0.734,
respectively.  At $d=22$\,m they fall to 0.553 and 0.472.  ViSQOL likewise decreases
from 3.620/3.331 at $d=2$\,m to 2.167/1.771 at $d=20$\,m and reaches the
minimum score of 1.0 for both languages at $d=22$\,m.  Using STOI 0.6 as a
pre-declared engineering intelligibility threshold therefore places the
observed midpoint-distance boundary between 20 and 22\,m.

\begin{figure*}[t]
\centering
\captionsetup{skip=6pt}
\captionsetup[subfigure]{skip=3pt}
\begin{subfigure}[t]{0.24\linewidth}
  \includegraphics[width=\linewidth]{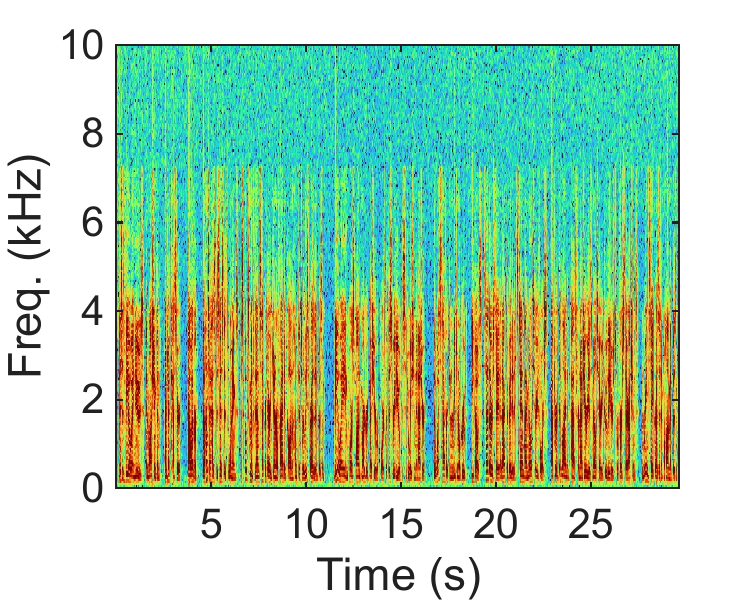}
  \caption{Midpoint: 2\,m + 2\,m.}
\end{subfigure}\hfill
\begin{subfigure}[t]{0.24\linewidth}
  \includegraphics[width=\linewidth]{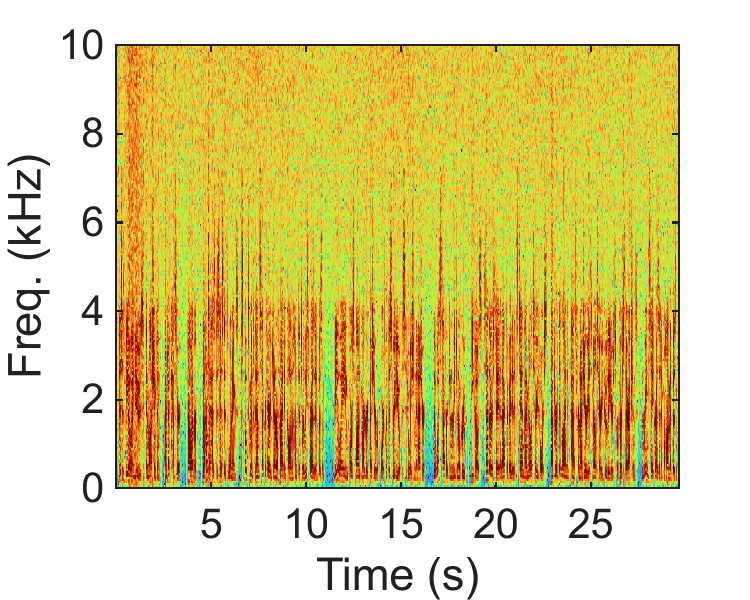}
  \caption{Midpoint: 10\,m + 10\,m.}
\end{subfigure}\hfill
\begin{subfigure}[t]{0.24\linewidth}
  \includegraphics[width=\linewidth]{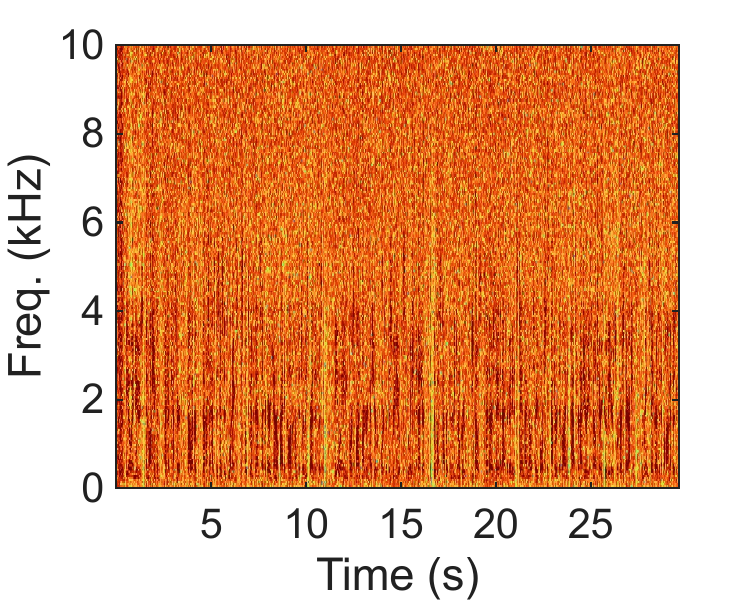}
  \caption{Midpoint: 20\,m + 20\,m.}
\end{subfigure}\hfill
\begin{subfigure}[t]{0.24\linewidth}
  \includegraphics[width=\linewidth]{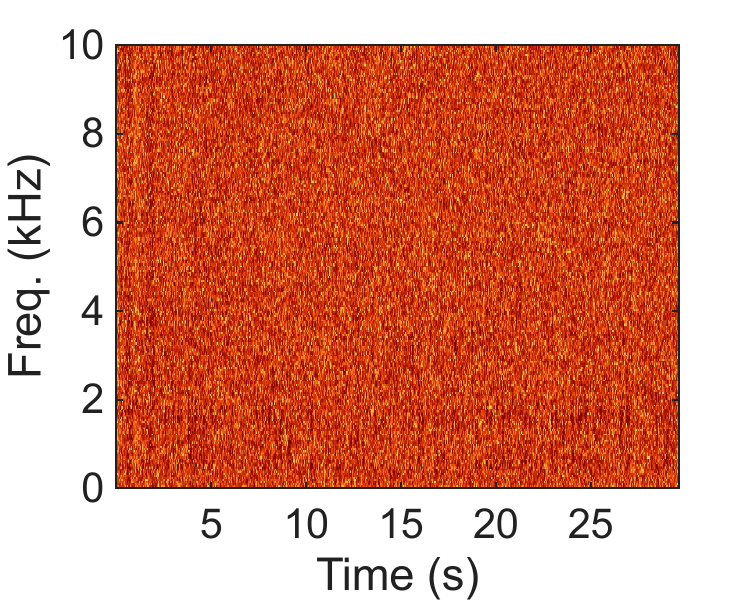}
  \caption{Midpoint: 22\,m + 22\,m.}
\end{subfigure}
\caption{\textbf{Recovered English spectrograms versus midpoint distance.}}
\Description{Four English speech spectrograms, each with equal transmitter-to-tag and tag-to-receiver distances of 2, 10, 20, and 22 meters. The speech pattern loses contrast at 22 meters.}
\label{fig:eval:range_spectrograms}
\end{figure*}

Figure~\ref{fig:eval:range_spectrograms} shows the transition: harmonic speech
structure remains visible through 20\,m, whereas the 22\,m recording loses
speech-to-background contrast.  Thus, \sys sustains intelligible speech at the
room-scale $(d_1,d_2)=(20,20)$\,m operating point.

\setlength{\floatsep}{9pt plus 2pt minus 1pt}
\setlength{\textfloatsep}{11pt plus 3pt minus 2pt}
\setlength{\dbltextfloatsep}{11pt plus 3pt minus 2pt}

\subsection{Human-Body NLoS Blockage}
\label{sec:eval:nlos}

Body shadowing is common when a badge-mounted microphone is used around a
conference table.  We therefore place a person directly on either the
Tx--tag or tag--Rx propagation path, as shown in
Fig.~\ref{fig:eval:nlos_setup}, while retaining the same 776.7\,kHz tag,
radio configuration, smartphone playback, and 1\,cm speaker--microphone
spacing used in the preceding audio experiments.  We play the 30\,s English
and Mandarin signals.  Three no-blockage captures provide the control group,
and six additional captures place a person on one of the two propagation
hops.

\begin{figure}[t]
\centering
\captionsetup{skip=6pt}
\captionsetup[subfigure]{skip=3pt}
\begin{subfigure}[t]{0.49\columnwidth}
  \includegraphics[width=\linewidth]{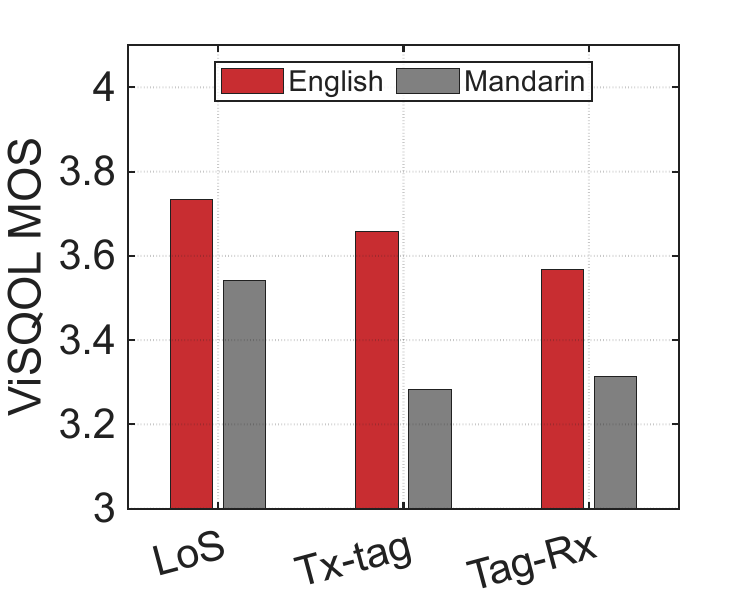}
  \caption{Perceptual quality.}
\end{subfigure}\hfill
\begin{subfigure}[t]{0.49\columnwidth}
  \includegraphics[width=\linewidth]{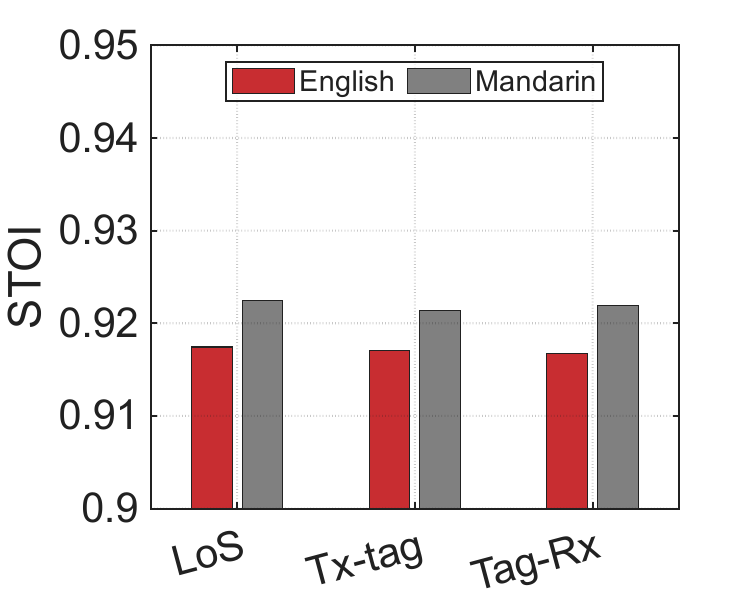}
  \caption{Speech intelligibility.}
\end{subfigure}
\caption{\textbf{Speech quality under human-body blockage.}}
\Description{English and Mandarin speech quality under line-of-sight conditions, transmitter-to-tag blockage, and tag-to-receiver blockage. Intelligibility remains nearly constant.}
\label{fig:eval:nlos_quality}
\end{figure}

All nine captures recover both synchronization markers.  As shown in
Fig.~\ref{fig:eval:nlos_quality}, ViSQOL decreases by only 0.07--0.26 MOS
relative to the language-matched no-blockage control, and the largest
absolute change in STOI is 0.0012.  Thus, \sys preserves speech intelligibility
when a person blocks either propagation hop in the measured deployment.

\subsection{Concurrent FM Backscatter}
\label{sec:eval:concurrency}

\begin{figure}[t]
\centering
\captionsetup{skip=6pt}
\captionsetup[subfigure]{skip=3pt}
\includegraphics[width=\linewidth]{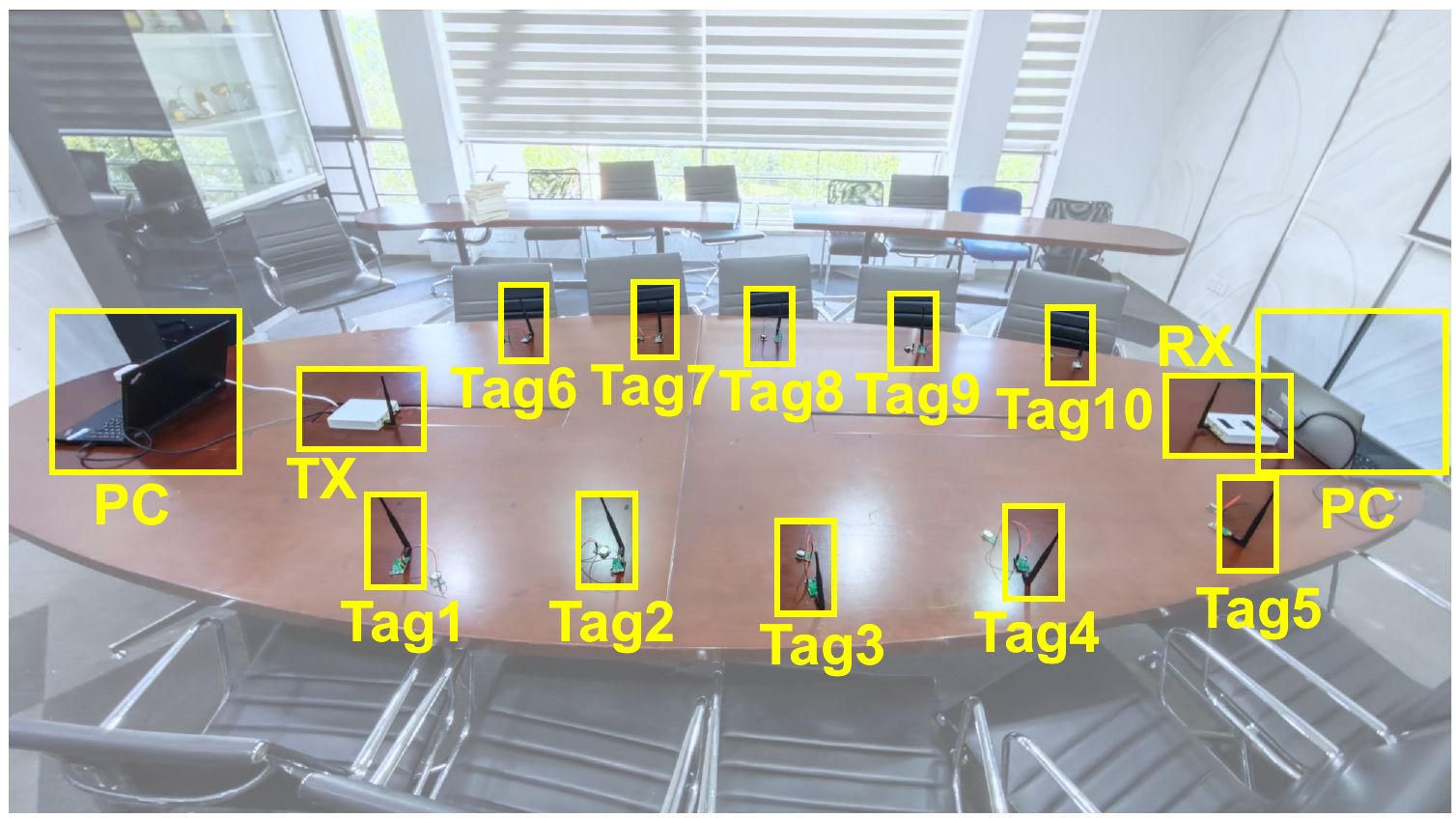}
\caption{\textbf{Ten-tag concurrent deployment.}}
\Description{Ten physical tags are distributed around a conference table,
with the transmitter, receiver, and their control PCs placed at the two ends.}
\label{fig:eval:concurrent_setup}
\end{figure}

Figure~\ref{fig:eval:concurrent_setup} shows the ten tags distributed around
the conference table, with the Tx and Rx placed at opposite ends.

\begin{figure}[t]
\centering
\captionsetup{skip=6pt}
\captionsetup[subfigure]{skip=3pt}
\includegraphics[width=\columnwidth]{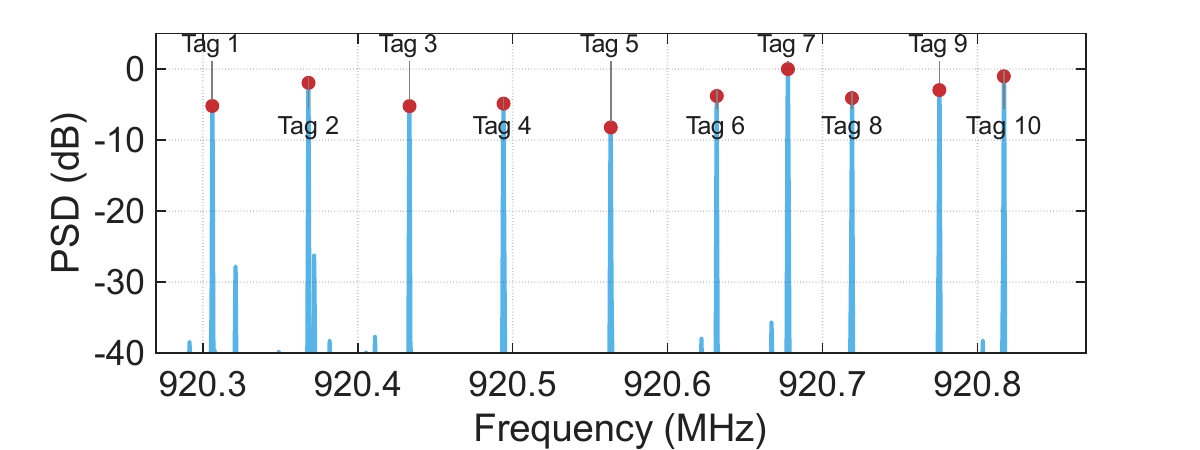}
\caption{\textbf{Ten simultaneously active tag subcarriers.}}
\Description{The received spectrum contains ten distinct subcarrier peaks labeled by tag.}
\label{fig:eval:ten_tags}
\end{figure}

\textbf{Ten-tag concurrent operation.}
We activate ten physical tags concurrently and repeat the capture three
times.  Fig.~\ref{fig:eval:ten_tags} shows ten persistent peaks in the power spectral density (PSD).
The labels follow the processing script's subcarrier order and are verified
against all three captures; measured offsets from the nominal peaks range
from 0.53 to 1.45\,kHz.  All three captures confirm stable separation and tag
identity under ten-tag concurrent operation.

\begin{figure}[t]
\centering
\captionsetup{skip=6pt}
\captionsetup[subfigure]{skip=3pt}
\begin{subfigure}[t]{0.49\columnwidth}
  \includegraphics[width=\linewidth]{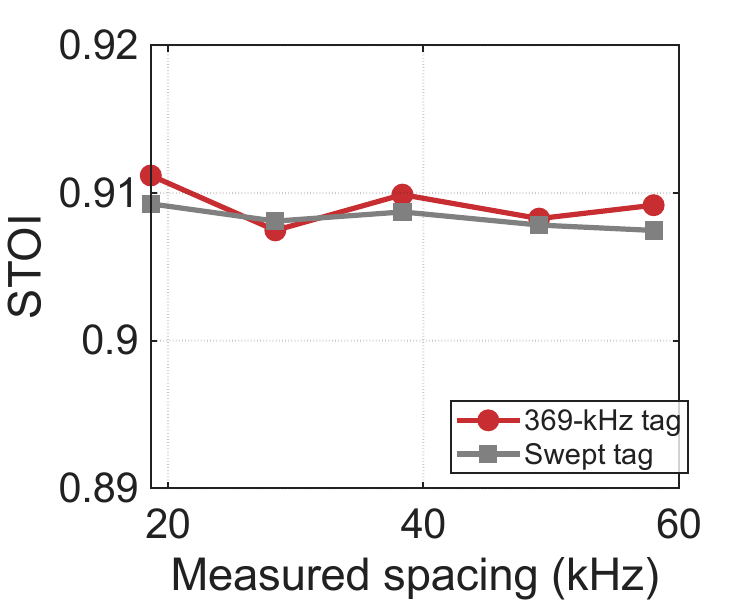}
  \caption{Speech intelligibility.}
\end{subfigure}\hfill
\begin{subfigure}[t]{0.49\columnwidth}
  \includegraphics[width=\linewidth]{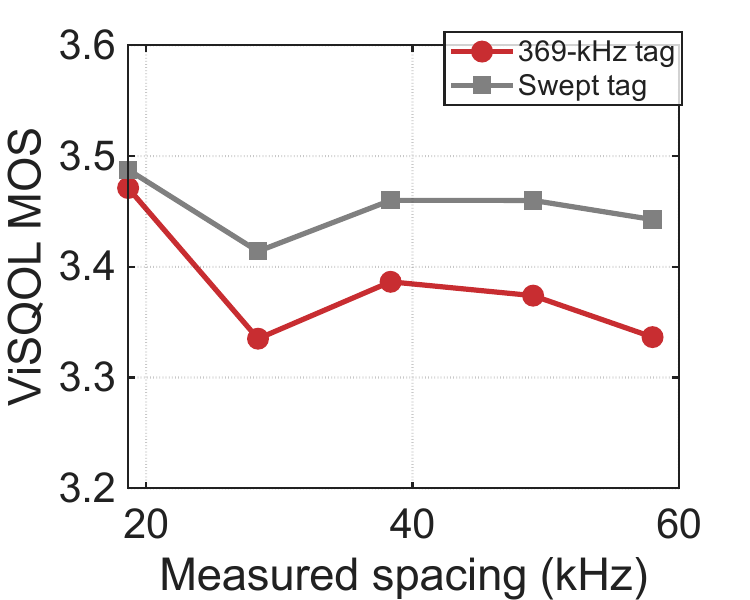}
  \caption{Perceptual quality.}
\end{subfigure}
\caption{\textbf{Two-tag audio quality versus measured \mbox{frequency spacing.}}}
\Description{Speech intelligibility and perceptual quality for a fixed tag and a swept tag at five measured subcarrier spacings.}
\label{fig:eval:spacing}
\end{figure}

\textbf{Frequency-spacing validation.}
We fix one tag near 369\,kHz and sweep the second tag to nominal gaps of
22--61\,kHz while both receive the same 30\,s English playback.  Static VCO
offset makes the measured gaps 18.7--58.0\,kHz, so Fig.~\ref{fig:eval:spacing}
uses the measured values.  All ten file-channel pairs synchronize.  Across the
sweep, STOI remains 0.907--0.911 and ViSQOL remains 3.34--3.49.  At the smallest
18.7\,kHz gap, the two channels achieve STOI 0.911/0.909 and ViSQOL 3.47/3.49,
while the weaker spectral peak remains 56.7\,dB above the inter-peak valley.
Together, the ten-tag and spacing experiments show that \sys retains channel
identity and speech quality under concurrent operation, while validating the
18\,kHz measured-center budget from Section~\ref{sec:design:fdma}.

Overall, \sys preserves speech quality over room-scale links and supports
robust ten-tag concurrent operation.

\section{Related Work}
\label{sec:related}

Prior systems establish continuous audio, co-located multi-track capture, in-band phase embedding, batteryless FM voice, and low-power acoustic sensing, but their fidelity, range, and concurrency limits do not fit multi-user online meetings~\cite{Bai2022SPiDRUltralow,Chen2023RFMicLive,Chinthalapani2025AudioCastEnablingUbiquitous,Eid2023EnablingLongRange,Garg2021OwletEnablingSpatial,Li2026SingleChainAnalog,Piumwardane2023TowardsLowcost,Piumwardane2024UnlockingPotentialLow,talla2017batteryfree,wang2017fm,wang2025tagmic,zhao2021microphone,zou2025satori}.

Analog sensing systems bind physical variables directly to RF structure, while low-power RF platforms move complexity to infrastructure~\cite{Ahmed2023BatteryfreeWideband,Bae2022OmniScatterextremesensitivity,Biradavolu2025ECSenseRadio,Dong2025PassiveBLETowardsFully,Dsouza2026CheetahNewParadigm,Dsouza2024DensorIntraoralBattery,Guo2022RFTransformerUnified,King2023PlatypusSubmm,Jiao2023BioScatterLowPower,Lu2023MillimeterWaveBackscatter,Mazaheri2021mmTagmillimeterwave,Medaranga2025UnravelingMissingLink,Okubo2024IntegratedTwoway,Piumwardane2022HarmonicIDIdentificationSystem,Qian2023UniScatterMetamaterialBackscatter,Shah2023GoingBeyondBackscatter,Soltanaghaei2021TagFiLocatingUltra,Soltanaghaei2021MillimetrommWaveretro,Patabandige2026MicrowattMicrowaveM,Sun2021Healthydiaperingpassive,Varshney2022Judoaddressingenergy,Wang2022UltraLowLatency,Xu2022LowLatencyVisible,Zhao2026DeformInformPersistent}. \sys follows this philosophy, but co-designs FM fidelity, commissioned FDMA, and channel spacing for room-scale distributed audio.

\section{Conclusion}
\label{sec:conclusion}

\sys combines high-fidelity distributed audio, 20\,m midpoint reach, and ten-tag concurrent access in a 544\,$\mu$W PCB tag. Against the ADC baseline, its sustained-speech gap is 0.0012 STOI and 0.022 ViSQOL MOS, and peak ViSQOL reaches 3.76. At $(d_1,d_2)=(20,20)$\,m, English/Mandarin STOI remains 0.801/0.734. Human blockage changes STOI by at most 0.0012. Its 1.012--2.874\,$\mu$W simulated IC core projects a 293.0--294.9\,$\mu$W complete tag with the measured \mbox{audio front end.}

\pagebreak
\renewcommand{\bibfont}{\fontsize{8}{9.35}\selectfont}
\bibliographystyle{plain}
\bibliography{references}

\end{document}